\documentclass[letterpaper,journal]{IEEEtran}
\usepackage{amsmath,amsfonts}
\usepackage{array}
\usepackage[caption=false,font=normalsize,labelfont=sf,textfont=sf]{subfig}
\usepackage{textcomp}
\usepackage{stfloats}
\usepackage{url}
\usepackage{verbatim}
\usepackage{graphicx}
\usepackage{cite}
\usepackage{makecell}
\usepackage[dvipsnames]{xcolor} 
\usepackage[colorlinks=true, linkcolor=ForestGreen, citecolor=MidnightBlue, urlcolor=blue]{hyperref} % readability for draft
\begin{document}

% \title{Power System Dynamic Response Characterization via Local DeepONet Composition}
\title{Network Composition of Local Neural Operators for Predicting Power System Dynamics Across Topologies}

\author{Zongqi~Hu, Ahmed~Mesfer~Alkhudaydi and 
        Bai~Cui,~\IEEEmembership{Member,~IEEE}% <-this % stops a space
\thanks{Z. Hu, A. M. Alkhudaydi and B. Cui are with the Department
of Electrical and Computer Engineering, Iowa State University, Ames,
IA, 50011 USA. Email: \{zqhu, ahmed92, baicui\}@iastate.edu}}



\maketitle

\begin{abstract}
Power system dynamic surrogate models that have an accurate dynamic safety prediction under given system topology may fail to generalize to a new topology. We propose a composition framework by using Newton iteration to overcome this gap by considering causality-aware DeepONet and composing via topology. This model is trained with local information to learn the dynamic response of grid-forming IBR and data center load, which does not rely on topology, with the input and output predicted through model and network algebraic equations. Our method is compared with Graph Convolutional Network and Graph Attention Network on IEEE $9$-bus and $39$-bus systems. Our method shows a higher voltage, current, and rotor angular speed deviation prediction accuracy, as well as a superior generalization capability in unseen topologies. 
\end{abstract}


\section{Introduction}
\IEEEPARstart{T}{ransmission} reconfiguration (TR), including transmission switching \cite{fisher2008optimal} and busbar splitting \cite{heidarifar2016network}, is regaining popularity as an effective non-wire alternative that improves system transfer capacity, reliability, and economics. However, traditional TR framework focus on steady-state constraints, neglecting dynamic frequency stability. The 2019 UK power outage \cite{eso2019technical} reminds that steady state $N-1$ contingency security is insufficient. Even though a specific topology might be optimal from the perspective of cost, the removal of the transmission lines can possibly lower the system's capability when facing frequency stability issues.  

While embedding dynamic security constraints in operations, especially TR, is a classic problem \cite{chen1998optimal,chen2000reconfiguration}, incorporating time-domain simulation within a combinatorial problem remains extremely computationally demanding. There are extensive existing works focusing on incorporating frequency constraints in power system operation models. They can be classified into approximation method and machine learning (ML) based approach. The RoCoF happens quickly after the disturbance, which can be constrained linearly \cite{zhang2025incorporating,liu2023modeling,zhou2023frequency,tuo2022security,paturet2020stochastic}. Frequency nadir cannot be expressed linearly, so piecewise linearization method is applied in \cite{zhang2020modeling} to use a set of linear constraints to approximate the non-linear constraint. However, the approximation method constrains the system's frequency, while neglecting the frequency change at single component. In terms of ML based approach, extreme learning machine-based prediction model is used in \cite{liu2023modeling}, where the maximum frequency drop can be forecasted according to generators' dynamic parameters. An input convex neural network (ICNN) is referred to establish a mapping from operational point to stability index (stable or unstable) \cite{wu2023transient}. Similarly, stability index is also used in \cite{su2021deep}, where deep belief network is integrated with the reference-point-based non-dominated sorting genetic algorithm to develop the new multi-objective optimization framework. Besides, a data-driven method is employed to formulate a mapping between the frequency feature space and power imbalance threshold to constrain nadir \cite{zhang2025modeling}. The neural network containing ReLU activation function is formulated as linear constraints containing binary variables through big-M method  \cite{zhang2025modeling,anderson2020strong}. In \cite{liu2024frequency}, the frequency nadir is constrained by a regression model, where the nadir can be expressed as a linear combination of system inertia, total headroom, and system's largest generation outage capacity. Those data-driven methods are efficient, but trained in a fixed topology and fails to generalize to different topologies.

Therefore, a useful dynamic surrogate for this setting is desirable, which needs to be not only optimization-compatible but also generalizable across network topologies without retraining. To improve the flexibility and modularity, component-based learning has become an effective approach for dynamic simulation. For example, \cite{moya2023approximating,zhang2026time} recursively deploy a generator DeepONet or physics-informed DeepONet within a numerical simulator; PINNSim reconnects component-level physics-informed neural networks through root finding \cite{stiasny2024pinnsim}; direct trajectory predictions using Bayesian and Probabilistic DeepONet to improve the prediction reliability is used in \cite{moya2023deeponet}; and component trajectories are predicted from prescribed time-varying inputs using physics-informed DeepONets \cite{karampinis2027neural}. In addition, PINN and implicit Runge-Kutta are utilized to solve the stiff DAE \cite{moya2023dae}, and trained component operators are composed independently through cascaded Newton layers with exact algebraic closure \cite{le2026physics}. These methods demonstrate the value of compositional learning. Building on this direction, we study causal voltage-to-current component models and their network composition under changes in topology.

There are also significant research efforts in developing learning-informed operation tools. Learning-based dynamic security regions and trajectories have been embedded in OPF and unit commitment problems \cite{murzakhanov2022neural,garcia2025tscopf,zhang2024transient}, which are generally done using system-dependent surrogate models. For reconfigurable networks, DeepOPF-FT predicts static AC-OPF solutions across topology and admittance inputs \cite{zhou2023deepopfft}, DeepGraphONet transfers dynamic predictions across unseen subgraphs \cite{sun2023deepgraphonet}, and ReLU power flow surrogates support static AC optimal transmission switching \cite{cho2023topology}. While these approaches represent topology control within the optimizer, they do not preserve topology as explicit physical constraints interconnecting reusable local dynamic operators that supply the component trajectories, and therefore may suffer from generalizability issues. 

In~\cite{hu2026compositional}, we use causal operators to learn the current response of terminal voltage for synchronous generators and couple them through AC network equations in a mixed-integer formulation. In this work, we extend the approach to other power system dynamic shunt components including grid-forming inverters and data center loads. For computational tractability, the full dynamic trajectories are predicted through Newton iteration using the trained device model composed with network models. In this way, topology is excluded from the learned operators and only appears as explicit network equations. Our contributions are:

% In this paper, we address the gap that lies at the intersection of these works. We train a causality-aware DeepONet to capture the input-output relationship of a device by mapping its initial condition and terminal voltage trajectory to its current injection trajectories. They are then recomposed through explicit network equations for any topology without retraining. The full dynamic trajectories are predicted through Newton iteration. In this way, topology is excluded from the learned operators and only appears as explicit network equations. Our contributions are:
\begin{itemize}
    \item We develop a composition framework to predict the dynamic trajectories using Newton iteration, where the local data-driven operators can learn the response of grid-forming IBR and data center load;
    \item We evaluate the performance on the IEEE $9$-bus and $39$-bus systems, showing that each component library can be physically recomposed and have good dynamic response prediction accuracy within its tested operating domain; and
    \item We show the composition framework has an advantage of generalization capability used in unseen topologies.
\end{itemize}

The rest of this paper is structured as follows. A causality-aware DeepONet is described in Section II. In Section III, dynamic response characterization via local operators composition is given. Case study is included in Section IV. Section V concludes.

The comparison of our proposed method with existing surrogate models and time-domain simulation can be observed in Table \ref{tab:method_comparison}.

\begin{table*}[!t]
\centering
\caption{Comparison of dynamic trajectory evaluation methods.}
\label{tab:method_comparison}
\renewcommand{\arraystretch}{1.15}
\setlength{\tabcolsep}{6pt}
\begin{tabular}{lccccc}
\hline
\textbf{Method} &
\textbf{Mechanism} &
\textbf{\makecell{Sequential}}&
\textbf{\makecell{Require True External\\Time-varying Input}}&
\textbf{Physics} &
\textbf{Output} \\
\hline

TDS &
Numerical simulation &
Yes &
No &
Yes &
Dynamic trajectories \\

PINNSim &
Physics-informed simulation &
Yes &
No &
Yes &
Dynamic trajectories \\

Direct neural prediction &
Surrogate prediction &
No &
Yes &
No/Partial &
Output trajectory \\

\textbf{Composition framework (Proposed)} &
\textbf{Trajectory characterization} &
\textbf{Yes} &
\textbf{No} &
\textbf{Yes} &
\textbf{Dynamic trajectories} \\

\hline
\end{tabular}
\end{table*}

\section{Causality-aware Deep operator network}

\subsection{Problem Formulation}

The transient behavior or long-term dynamics of an interconnected system can be generally characterized by a set of non-linear Ordinary Differential Equations (ODEs):
\begin{align}
    \frac{d}{dt}\mathbf{x}(t)&=f(t,\mathbf{x}(t),\mathbf{u}(t);\boldsymbol{\mu})\\
    \mathbf{x}(0)&=x_0  
\end{align}
where $f$ maps state and input to state derivative. $\mathbf{x}(t)$ denotes the state vector that evolves over time $t$. $\mathbf{u}(t)$ stands for external time-varying inputs or control trajectories. Vector $\boldsymbol{\mu}$ contains the static system parameters excluding topology information. $x_0$ is the initial status.

For complex multi-bus power grids, an explicit expression for the solution operator $\mathcal{O}: (x_0,\mathbf{u},\boldsymbol{\mu})\to \mathbf{x}(t)$ is generally intractable due to severe nonlinearities. Traditional transient stability assessment relies heavily on time-domain numerical integration techniques, which discretizes the continuous-time dynamics over a finite time horizon and solves iteratively.

To overcome the computation burden of repetitive numerical integration in time-domain simulations, an approximation is applied by incorporating an efficient surrogate model:
\begin{equation}
    \hat{\mathbf{x}}(t, x_0, \mathbf{u}; \boldsymbol{\mu}) \approx \mathbf{x}(t, x_0, \mathbf{u}; \boldsymbol{\mu}), \quad t \in [0, T]
\end{equation}
According to the Universal Operator Approximation Theorem proposed in \cite{chen1995universal}, a continuous operator $\mathcal{O}$ can be approximated by a dual-network structure, designated as Deep Operator Network (DeepONet), which factorizes the continuous field into a linear combination of trainable branch, trunk, and linear functions.

\subsection{Causal Branch Network}

\begin{figure}[!t]
    \centering
    \includegraphics[width=1.0\linewidth]{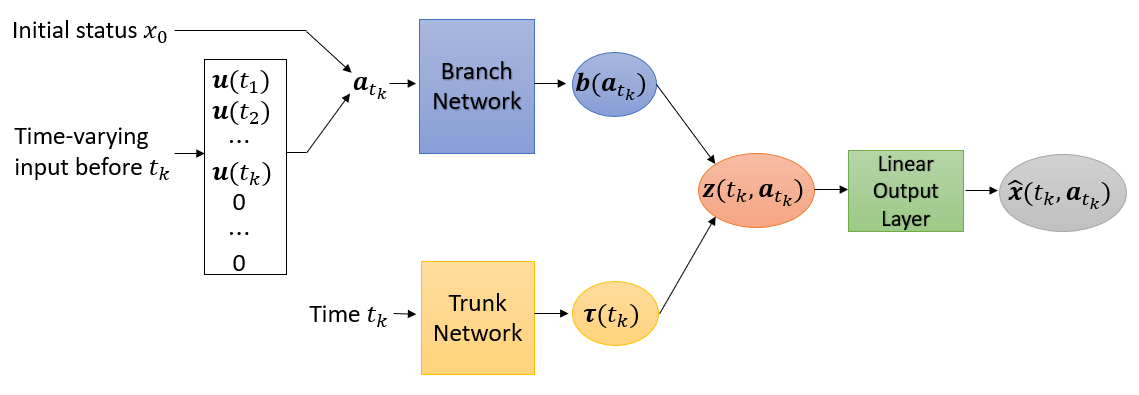}
    \caption{DeepONet structure.}
    \label{fig:DeepONet structure}
\end{figure}

The Branch Network projects the discrete, high-dimensional spatial parameters into a compact latent space. The time-varying inputs need to be represented discretely, and one straightforward approach is to employ certain amount of sensor locations $\{t_i\}_{i=0}^{m} \subseteq [0,T]$. Therefore, the continuous time-varying input will be represented as $(\mathbf{u}(t_0),\mathbf{u}(t_1),\cdots,\mathbf{u}(t_m))$. Let $\mathbf{a}_{t_k}$ be the input vector representing the grid's operating condition including the initial status and time-varying input until time $t_k$ by applying zero-padding shifting \cite{liu2022causality}, which will be fed to the Branch Network, shown in Fig. \ref{fig:DeepONet structure}. The branch network can be written as:
\[
\begin{cases}
    \mathbf{h}_{b,t_k} = \sigma \left(\mathbf{W}_b^{(1)} \mathbf{a}_{t_k} + \mathbf{b}_b^{(1)}\right)\\
    \mathbf{b}(\mathbf{a}_{t_k}) = \mathbf{W}_b^{(2)}\mathbf{h}_{b,t_k} + \mathbf{b}_b^{(2)}
\end{cases}
\]
where $\mathbf{W}_b$ and $\mathbf{b}_b$ denote the weight matrix and bias vector, respectively.

\subsection{Trunk Network}

The Trunk Network maps a scalar query time $t_k$ to the same latent space via a compact architecture:
$$
\begin{cases}\mathbf{h}_{\tau,t_k} = \sigma \left( \mathbf{W}_\tau^{(1)}t_k + \mathbf{b}_\tau^{(1)} \right) \\
\boldsymbol{\tau}(t_k) = \mathbf{W}_\tau^{(2)} \mathbf{h}_{\tau,t_k} + \mathbf{b}_\tau^{(2)}
\end{cases}
$$
where $\mathbf{W}_\tau$ and $\mathbf{b}_\tau$ denote the weight matrix and bias vector. Both branch and trunk network use one hidden layer with $128$ ReLU units and the final output dimension is $64$.

\subsection{Linear Output Layer}

Once the spatial and temporal coefficients are extracted, the output of the operator is generated via:
\begin{equation}
    \mathbf{z}(t_k, \mathbf{a}_{t_k}) = \mathbf{b}(\mathbf{a}_{t_k}) \odot \boldsymbol{\tau}(t_k) \in \mathbb{R}^p, \quad \forall t_k
\end{equation}

To reconstruct the continuous field back to the physical scale of the multi-bus system, the output is passed through a linear output layer:
\begin{equation}
    \hat{\mathbf{x}}(t_k, \mathbf{a}_{t_k}) = \mathbf{W}_{l} \cdot \mathbf{z}(t_k, \mathbf{a}_{t_k})  + \mathbf{b}_{l}
\end{equation}
where $\hat{\mathbf{x}}(t_k, \mathbf{a}_{t_k})$ is the state predictions at time step $t_k$. There is no hidden layer or activation function in this layer.

\section{Dynamic Response Characterization Via Local Operators Composition}

\subsection{Interconnected Component System}
Consider a graph $\mathcal{G}=(\mathcal{V}, \mathcal{E})$, where $\mathcal{V}$ is the vertex set and $\mathcal{E}\subseteq \mathcal{V} \times \mathcal{V}$ is the undirected edge set. The generation source includes synchronous generator (SG) and grid-forming (GFM) IBR. The system also includes data center load (DCL).

\subsubsection{SG model}
An eighth-order SG model is used in this paper, where the detailed modeling can be found in \cite{7553421}. An ST1A excitation dynamics is applied with built-in automatic voltage regulator (AVR) \cite{7553421}. A simplified power system stabilizer (PSS) containing a two-stage lead-lag compensator \cite{kundur1994} is equipped to improve the AVR stability. A first-order governor approximation is written as:
\begin{equation}
    T_{g,i}\frac{dP_{m,i}}{dt}=P_{m,i}^{\text{cmd}}-P_{m,i}
\end{equation}
where
\begin{equation}
P_{m,i}^{\text{cmd}}=P_{\text{ref},i}-\frac{\omega_{i}}{R_i}
\end{equation}
In the above two equations, $T_{g,i}$ is the governor time constant. $R_i$ is droop coefficient. $P_{\text{ref},i}$ is the reference mechanical power. $\omega_{i}$ is per-unit rotor speed deviation. The dynamic parameters can be found in \cite{tayyebi2019gridformingconverters}. Furthermore, a linearized model is used to represent SG's dynamic response, which is described in Appendix.

\subsubsection{GFM IBR model}
A 12-state droop-controlled grid-forming IBR is used, where the state vector is defined as
\begin{equation}
\begin{aligned}
\mathbf{x}_{\mathrm{IBR}}(t) =
\big[&
\theta,\,
\xi_{\mathrm{out}},
v_{\mathrm{dc}},
i_{\tau},
i_{s,\alpha},
i_{s,\beta},\\
&
v_{\alpha},
v_{\beta},
\xi_{v,d},
\xi_{v,q},
\xi_{i,d},
\xi_{i,q}
\big]^{\mathsf T}.
\end{aligned}
\label{ibr_state}
\end{equation}
where $\theta$ is the converter reference angle, $\xi_{\mathrm{out}}$ is the outer voltage-regulator integrator state, $v_{\mathrm{dc}}$ is the DC-link
voltage, and $i_{\tau}$ is the DC-source current lag state. The variables $i_{s,\alpha}$ and $i_{s,\beta}$ represent the converter-side filter currents, while $v_{\alpha}$ and $v_{\beta}$ are the filter capacitor voltages. The states $\xi_{v,d}$ and $\xi_{v,q}$ are the integrator states of the AC voltage controller, whereas $\xi_{i,d}$ and $\xi_{i,q}$ are the integrator states of the AC current controller.

\begin{figure*}[!t]
    \centering
    \includegraphics[width=1.0\textwidth]{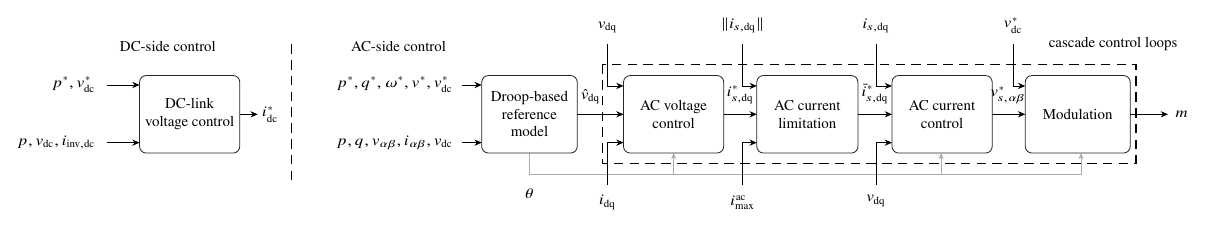}
    \caption{Control architecture of the droop based grid-forming
    converter with current limitation in
    \cite[Fig.~4]{tayyebi2020frequency}.}
    \label{fig:gfm_control}
\end{figure*}

The control architecture of the droop-based grid-forming converter (GFM) considered in this study is illustrated in Fig.~\ref{fig:gfm_control}, as in \cite{tayyebi2020frequency}.
This structure incorporates droop control together with DC-link voltage regulation and inner AC voltage and current control loops. The droop control determines the converter frequency, which is integrated to obtain the phase angle. The AC voltage controller generates the current reference, which is limited before being sent to the inner current controller. The output of the current controller is then used to generate the modulation signals.

The IBR dynamic model is a black-box, so we aim to use a data-driven approach to learn its dynamic response. Our objective is to predict the injected current $\{i_{\text{IBR}}^t\}_{t=1}^{T}$ based on the initial conditions $i_{\text{IBR}}^0$ and time-varying terminal voltage trajectory $\left\{v^t \right\}_{t=1}^{T}$. For the IBR, the current trajectory prediction is formulated as:
\begin{equation}
\hat{\mathbf{i}}_{\text{IBR}}^k = \mathcal{O}_{\text{IBR}} \left(t_k, [i_{\text{IBR}}^0, P_0, Q_0], \left\{v^t \right\}_{t=0}^{k}\right)
 \label{IBR operator}
\end{equation}

\subsubsection{DCL model}
The DCL includes four components: a constant server load modeled as a wye-connected load, a cooling system modeled as an induction machine squirrel-cage motor. The squirrel-cage induction motor is modeled in a synchronously rotating $d$-$q$ reference frame with fifth-order $d$-$q$ state-space model as in \cite{krause2013,kundur1994}. Voltage dependent IT equipment modeled as a ZIP dynamic load. This load is represented using the standard ZIP formulation\cite{milano2010,kosterev2008wecc}. The uninterruptible power supply (UPS) of each DCL is modeled as a charging load. An operator is also used to represent the dynamic response of DCL, with
\begin{equation}
\hat{\mathbf{i}}_{\text{DCL}}^k = \mathcal{O}_{\text{DCL}} \left(t_k, [i_{\text{DCL}}^0, P_0, Q_0], \left\{v^t \right\}_{t=0}^{k}\right)
 \label{DCL operator}
\end{equation}

\subsection{AC Network Composition Using Newton Iteration}

SG can be divided into two categories, where linearized model can be used to represent the states and current trajectories based on initial conditions and terminal bus voltage trajectory:
\begin{equation}
\left(\hat{x}_i^k,\hat{i}_{\text{SG},i}^k\right)=\mathcal{H}_i\left(x_i^0,\{v_i^q\}_{q=0}^k,t_k\right)
\end{equation}
and the dynamic response of SG can be learned by operator:
\begin{equation}
\hat{\mathbf{i}}_{\text{SG}}^k = \mathcal{O}_{\text{SG}} \left(t_k, x^0, \left\{v^t \right\}_{t=0}^{k}\right)
 \label{SG operator}
\end{equation}
where its initial condition $x^0$ includes the initial states shown in eq (\ref{eq:state}), initial current, and power output.

For GFM IBR and DCL, the current prediction can be expressed by eq (\ref{IBR operator}) and eq (\ref{DCL operator}). The operators are exactly represented, where the trunk network is precomputed, and the branch network is represented by affine layers and ReLU activation.

These injected currents are then formulated as vectors expressions $\hat{\mathbf{I}}_{\text{SG}}^k$ and  $\hat{\mathbf{I}}_{\text{IBR}}^k$, whose dimensions are both equal to the number of buses. The extracted current at DCL can be expressed as $\hat{\mathbf{I}}_{\text{DCL}}^k$. The element is zero if the corresponding bus does not connect with SG, IBR or DCL.  Load is modeled as constant impedance load, so
\begin{equation}
     I_{\text{load},s}^k=(y_{L,s}^0+\Delta y_{L,s}^k)V_s^k  
\end{equation}
or in vector form
\begin{align}
\mathbf{I}_{\text{load}}^k=&\mathbf{Y}_{L}^k\mathbf{V}^k\notag\\
    =&(\mathbf{Y}_{L}^0+\Delta \mathbf{Y}_{L}^k)\mathbf{V}^k    
\end{align}

\begin{figure}[!t]
    \centering
    \includegraphics[width=1.0\linewidth]{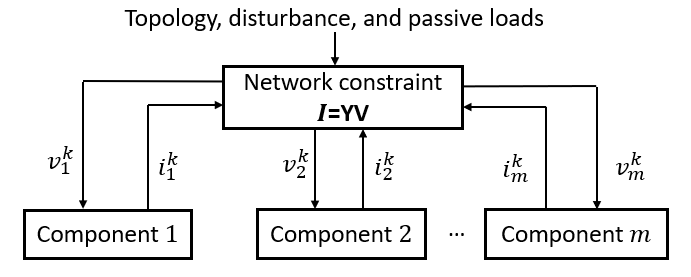}
    \caption{Illustration of network composition.}
    \label{fig:network composition}
\end{figure}

The discrete dynamic network constraint is expressed as:
\begin{equation}
\mathbf{I}_{\text{network}}^k=\mathbf{Y}_{\text{network}}^k\mathbf{V}^k+\mathbf{b}_{\text{hist}}^k
\end{equation}
where $\mathbf{Y}_{\text{network}}^k$ is the admittance matrix. The known history current vector $\mathbf{b}_{\text{hist}}^k$ accounts for the previously computed branch currents and capacitor voltages. The previous equation can be further written as:
\begin{equation}
\hat{\mathbf{I}}_{\text{SG}}^k+\hat{\mathbf{I}}_{\text{IBR}}^k-\hat{\mathbf{I}}_{\text{DCL}}^k-\mathbf{Y}_{L}^k\mathbf{V}^k=\mathbf{Y}_{\text{network}}^k\mathbf{V}^k+\mathbf{b}_{\text{hist}}^k    
\end{equation}
which is also shown in Fig. \ref{fig:network composition}, where the components can be SG, IBR, and DCL. 
So the current balance residual can be represented as:
\begin{equation}
\mathbf{r}^k(\mathbf{V}^k)=\hat{\mathbf{I}}_{\text{SG}}^k+\hat{\mathbf{I}}_{\text{IBR}}^k-\hat{\mathbf{I}}_{\text{DCL}}^k-\mathbf{Y}_{L}^k\mathbf{V}^k-\mathbf{Y}_{\text{network}}^k\mathbf{V}^k-\mathbf{b}_{\text{hist}}^k 
\end{equation}
The composition problem requires $\mathbf{r}^k(\mathbf{V}^k)=\mathbf{0}$.

To reduce the dimension, let $\mathcal{D}$ denote the buses connected to SG, IBR, or DCL, and the remaining buses are contained in set $\mathcal{P}$. Define
\begin{equation}
    \mathbf{H}^k=\mathbf{Y}_{L}^k+\mathbf{Y}_{\text{network}}^k
\end{equation}
and it can divided into several blocks as:
\begin{equation}
    \mathbf{H}^k=\begin{pmatrix}
        \mathbf{H}_{\mathcal{D}\mathcal{D}}^k & \mathbf{H}_{\mathcal{D}\mathcal{P}}^k\\
        \mathbf{H}_{\mathcal{P}\mathcal{D}}^k & \mathbf{H}_{\mathcal{P}\mathcal{P}}^k
    \end{pmatrix}
\end{equation}
since buses $\mathcal{P}$ do not have current injections, we have
\begin{equation}
    \mathbf{0}=\mathbf{H}_{\mathcal{P}\mathcal{D}}^k \mathbf{V}_{\mathcal{D}}^k+\mathbf{H}_{\mathcal{P}\mathcal{P}}^k \mathbf{V}_{\mathcal{P}}^k+\mathbf{b}_{\text{hist},\mathcal{P}}^k
\end{equation}
so their voltages can be represented as:
\begin{equation}
    \mathbf{V}_{\mathcal{P}}^k=-(\mathbf{H}_{\mathcal{P}\mathcal{P}}^k)^{-1}(\mathbf{H}_{\mathcal{P}\mathcal{D}}^k \mathbf{V}_{\mathcal{D}}^k+\mathbf{b}_{\text{hist},\mathcal{P}}^k)
\end{equation}
which results in 
\begin{align}
    \mathbf{r}^k_{\mathcal{D}}=&\hat{\mathbf{I}}_{\mathcal{D}}^k-\mathbf{H}_{\mathcal{D}\mathcal{D}}^k \mathbf{V}_{\mathcal{D}}^k-\mathbf{H}_{\mathcal{D}\mathcal{P}}^k \mathbf{V}_{\mathcal{P}}^k-\mathbf{b}_{\text{hist},\mathcal{D}}^k    \notag\\
    =&\hat{\mathbf{I}}_{\mathcal{D}}^k-(\mathbf{H}_{\mathcal{D}\mathcal{D}}^k-\mathbf{H}_{\mathcal{D}\mathcal{P}}^k(\mathbf{H}_{\mathcal{P}\mathcal{P}}^k)^{-1}\mathbf{H}_{\mathcal{P}\mathcal{D}}^k)\mathbf{V}_{\mathcal{D}}^k\notag\\
    -&(\mathbf{b}_{\text{hist},\mathcal{D}}^k-\mathbf{H}_{\mathcal{D}\mathcal{P}}^k(\mathbf{H}_{\mathcal{P}\mathcal{P}}^k)^{-1}\mathbf{b}_{\text{hist},\mathcal{P}}^k)
\end{align}

Define 
\begin{equation}
    \mathbf{z}^k=\begin{bmatrix}
        \text{Re}(V_{d_1}^k) \\ \text{Im}(V_{d_1}^k) \\ \cdots \\ \text{Re}(V_{d_m}^k) \\ \text{Im}(V_{d_m}^k)
    \end{bmatrix}
\end{equation}
where $d_i \in \mathcal{D}$, and $\mathbf{R}^k(\mathbf{z}^k)$ is formulated by stacking the real and imaginary parts in $\mathbf{r}^k_{\mathcal{D}}$. For a complex scalar $h$, define its real rectangular representation as:
\begin{equation}
    \mathcal{Q}(h)=\begin{bmatrix}
        \text{Re}(h) & -\text{Im}(h)\\
        \text{Im}(h) & \text{Re}(h)
    \end{bmatrix}
\end{equation}
Denote $\bar{\mathbf{H}}^k=\mathbf{H}_{\mathcal{D}\mathcal{D}}^k-\mathbf{H}_{\mathcal{D}\mathcal{P}}^k(\mathbf{H}_{\mathcal{P}\mathcal{P}}^k)^{-1}\mathbf{H}_{\mathcal{P}\mathcal{D}}^k$. Let $\mathcal{Q}_m(\bar{\mathbf{H}}^k)$ denote the $2m\times 2m$ matrix, where the $(a,b)$ block is $\mathcal{Q}(\bar{H}^k_{ab})$.

At $l$-th Newton iteration, the residual Jacobian can be expressed as
\begin{align}
    \mathbf{J}^{k,l} = &\left.\frac{\partial \mathbf{R}^k}{\partial \mathbf{z}^k}\right|_{\mathbf{z}^k=\mathbf{z}^{k,l}}\in \mathbb{R}^{2m\times 2m}
\end{align}
Because each local component depends on its own terminal bus voltage, the assembled Jacobian is
\begin{equation}
    \mathbf{J}^{k,l} = \text{blkdiag}\left(\mathbf{K}_{d_1}^{k,l},\ldots, \mathbf{K}_{d_m}^{k,l}\right)-\mathcal{Q}_m(\bar{\mathbf{H}}^k)
\end{equation}
where 
\begin{equation}
\mathbf{K}_{d}^{k,l}=\left.\frac{\partial \hat{\mathbf{i}}_d^k}{\partial \mathbf{v}_d^k}\right|_{\mathbf{v}_d^k=\mathbf{v}_d^{k,l}}
\end{equation}
Therefore, the $(a,b)$ block of Jacobian is
\begin{equation}
    \mathbf{J}^{k,l}_{ab}=\begin{cases}
        \mathbf{K}_{d_a}^{k,l}-\mathcal{Q}(\bar{H}^k_{aa}), & a=b\\
        -\mathcal{Q}(\bar{H}^k_{ab}), & a\ne b
    \end{cases}
\end{equation}

For an operator-represented component such as IBR, DCL, and one of SGs, let $\mathbf{a}_d^k$ be its branch input. At time step $k$, the initial condition and voltage history $\{v_d^q\}_{q<k}$ are constants, only the current voltage $\mathbf{v}_d^k$ is a variable. So the operator current sensitivity is:
\begin{equation}
    \mathbf{K}_{d,\text{op}}^{k,l}=\mathbf{W}_l\text{diag}\left(\mathbf{\tau}(t_k)\right)\mathbf{W}_b^{(2)}\mathbf{D}_{d}^{k,l}\mathbf{W}_b^{(1)}\frac{\partial \mathbf{a}_d^k}{\partial \mathbf{v}_d^k}
\end{equation}
where $\mathbf{D}_{d}^{k,l}=\text{diag}\left(\mathbf{1}_{\{u_{d,j}^{k,l}> 0\}}\right)$, with $u_{d}^{k,l}$ being the first layer output of the branch network and $j$ is the neuron index. So slope zero is selected at a zero ReLU pre-activation.

For linearized SG model at time step $k$, state $\Delta \mathbf{x}_i^{k-1}$ and voltage $\Delta \mathbf{v}_i^{k-1}$ are fixed. The discretized state response can be expressed as
\begin{equation}
    \Delta \mathbf{x}_i^k=\mathbf{\Phi}_i \Delta \mathbf{x}_i^{k-1}+\mathbf{\Gamma}_{i,-} \Delta \mathbf{v}_i^{k-1}+\mathbf{\Gamma}_{i,+} \Delta \mathbf{v}_i^{k}
\end{equation}
when both references remain at their equilibrium values. The matrices in the above equation can be expressed as:
\begin{align}
    \mathbf{\Phi}_i&=(\mathbf{I}-\frac{\Delta t}{2}\mathbf{A}_i)^{-1}(\mathbf{I}+\frac{\Delta t}{2}\mathbf{A}_i)\\
    \mathbf{\Gamma}_{i,-}&=\mathbf{\Gamma}_{i,+}=(\mathbf{I}-\frac{\Delta t}{2}\mathbf{A}_i)^{-1}\frac{\Delta t}{2}\mathbf{B}_{\mathbf{v},i}
\end{align}
Therefore, the SG sensitivity can be written as
\begin{equation}
    \mathbf{K}_{d,\text{SG}}^{k,l}=\frac{\partial \hat{\mathbf{i}}_i^k}{\partial \mathbf{v}_i^k}=\mathbf{C}_{I,i}\mathbf{\Gamma}_{i,+}+\mathbf{D}_{I,i}
\end{equation}

The Newton direction is obtained by solving
\begin{equation}
    \mathbf{J}^{k,l}\Delta \mathbf{z}^{k,l}=-\mathbf{R}^k(\mathbf{z}^{k,l})
\end{equation}
The initial iterate is warm-started from the previously accepted voltage,
\begin{equation}
    \mathbf{z}^{k,0}=\mathbf{z}^{k-1,*}
\end{equation}
and the iterate is updated by
\begin{equation}
\mathbf{z}^{k,l+1}=\mathbf{z}^{k,l}+\alpha^{k,l}\Delta \mathbf{z}^{k,l}
\end{equation}
a maximum voltage step is constrained to calculated $\Delta \mathbf{z}^{k,l}$, and the first $\alpha^{k,l}=2^{-q}$ is selected by satisfying
\begin{equation}
    \left\|
    \mathbf{R}^k(\mathbf{z}^{k,l}+\alpha^{k,l}\Delta \mathbf{z}^{k,l})
    \right\|_2\le (1-c\alpha^{k,l})
    \left\|
    \mathbf{R}^k(\mathbf{z}^{k,l})
    \right\|_2
\end{equation}
with $c=10^{-4}$.

A time step is accepted when
\begin{equation}
\max_{a=1,\ldots,m}\sqrt{(\mathbf{R}^k_{2a-1})^2+(\mathbf{R}^k_{2a})^2}\le \epsilon
\end{equation}
where $\epsilon$ is a current tolerance.

\section{Case studies}

The experiments are conducted in IEEE $9$-Bus and IEEE $39$-Bus systems. The simulation-level splits are listed in Table \ref{tab:dataset_split}. During model training, the checkpoint with the best performance in validation dataset will be saved. The operators are first evaluated using provided terminal bus voltage trajectories. The composition framework is then evaluated by solving the unknown bus voltage and current trajectories. Graph Convolutional Network (GCN) and Graph Attention Network (GAT) are included as benchmarks for prediction accuracy and computational time comparison. All computations were performed on a desktop computer equipped with an Intel(R) Xeon(R) W-1370 @ 2.90 GHz processor and 32 GB RAM.

\begin{table}[!t]
    \centering
    \caption{Dataset of two systems}
    \label{tab:dataset_split}
    \begin{tabular}{lrrr}
        \hline
        Dataset & Training & Validation & Test \\
        \hline
        $9$-bus simulations  & 35 & 10 & 5  \\
        $9$-bus IBR response  & 70 & 20 & 10 \\
        $39$-bus simulations & 25 & 10 & 5  \\
        $39$-bus DCL response & 50 & 20 & 10 \\
        \hline
    \end{tabular}
\end{table}

\subsection{IEEE 9-Bus System}

\begin{figure}[!t]
    \centering
\includegraphics[width=\columnwidth]{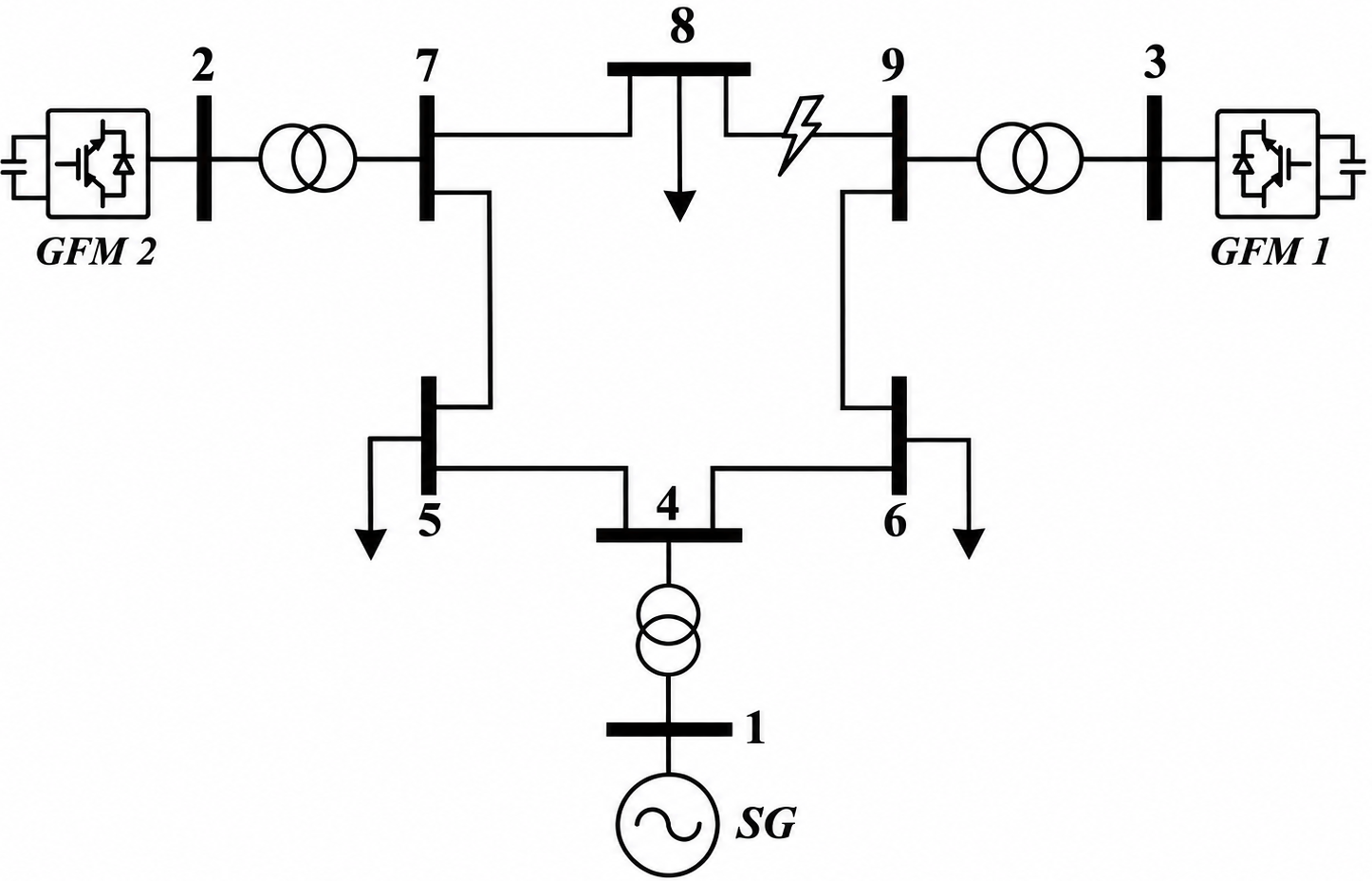}
    \caption{Single-line diagram of the IEEE 9-bus
             system with two converters GFM 1 (Bus 3) and GFM 2 (Bus 2).}
    \label{fig:ieee9}
\end{figure}

The modified IEEE $9$-bus system in \cite{tayyebi2020frequency} includes $1$ SG and $2$ GFM inverters as shown in Fig. \ref{fig:ieee9}. A total of $50$ simulation cases were created, which include $25$ load change cases and $25$ three-phase-to-ground fault cases. For the load-change cases, the active and reactive power variations were randomly selected, with magnitudes between $5\%$ and $15\%$ of their reference values at load bus $6$ . For the fault cases, the fault duration was varied between $60$ and $120$ ms, while the fault and ground resistances were randomly selected between $3$ and $10$ $\Omega$. Each simulation was run for $18$ s, with the disturbance applied at $15$ s. Both GFM inverters used droop control with an AC current limiter, which was enabled at $14.5$ s with a current-reference limit of $1.2$ pu. During the simulations, the dynamic responses of the SG and GFM inverters, that include frequency, voltage, current, power, and available internal states, were recorded at a sampling interval of $1$ ms. Predictions use a $10$ ms output grid, and are applied to $14.2$ - $16.2$ s time window. The plots in the $9$-bus system use the time horizon of $13$ - $18$ s, which is extended from the prediction time window.

\subsubsection{IBR Operator Accuracy and Causality}

The model to learn IBR's dynamic response is trained for $500$ epochs, with Adam optimizer \cite{kingma2014adam}, $1.0 \times 10^{-3}$ learning rate, and batch size is $8$. The input dimension to branch network is $406$. The loss is
\begin{equation}
\mathcal{L}=\mathcal{L}_{\text{traj}}+0.2\mathcal{L}_{\text{der}}+\mathcal{L}_{\text{mag}}+0.1\mathcal{L}_{\text{mag,der}}
\end{equation}
where $\mathcal{L}_{\text{traj}}$ is the current rectangular trajectory loss and $\mathcal{L}_{\text{der}}$ is the current derivative loss; the added terms penalize current magnitude and its derivative. Let $n=1,\ldots,N$ be trajectories and $t=0,1,\ldots,T$ denote the sampled times. For $c\in\{\mathrm{re},\mathrm{im}\}$, define the rectangular component error as
\begin{equation}
    e_{n,t}^c=\hat{I}_{n,t}^c-I_{n,t}^c
\end{equation}
The rectangular trajectory loss is
\begin{equation}
\mathcal L_{\mathrm{traj}}=\frac{1}{2N(T+1)}\sum_{n=1}^{N}\sum_{t=0}^{T}\sum_{c\in\{\mathrm{re},\mathrm{im}\}}\left(e_{n,t}^c\right)^2
\end{equation}
Derivatives are approximated using finite differences. The derivative loss is
\begin{equation}
\mathcal L_{\mathrm{der}}=\frac{1}{2NT}\sum_{n=1}^{N}\sum_{t=1}^{T}\sum_{c\in\{\mathrm{re},\mathrm{im}\}}\left(\frac{e_{n,t}^{c}-e_{n,t-1}^{c}}{\Delta t}\right)^2
\end{equation}
with time interval being $\Delta t$. The predicted and measured current magnitudes are
calculated from their physical rectangular
components
\begin{align}
\hat{M}_n^t&=\sqrt{(\hat{I}_{n,t}^{\mathrm{re}})^2+(\hat{I}_{n,t}^{\mathrm{im}})^2}\\
M_n^t&=\sqrt{(I_{n,t}^{\mathrm{re}})^2+(I_{n,t}^{\mathrm{im}})^2}
\end{align}
Defining $e_{n,t}^M=\hat{M}_n^t-M_n^t$, the magnitude and its derivative losses are
\begin{align}
\mathcal L_{\mathrm{mag}}&=\frac{1}{N(T+1)}\sum_{n=1}^{N}\sum_{t=0}^{T}\left(e_{n,t}^M\right)^2\\
\mathcal L_{\mathrm{mag,der}}&=\frac{1}{NT}\sum_{n=1}^{N}\sum_{t=1}^{T}\left(\frac{e_{n,t}^M-e_{n,t-1}^M}{\Delta t}\right)^2
\end{align}

\begin{figure}[!t]
    \centering
    \includegraphics[width=0.9\linewidth]{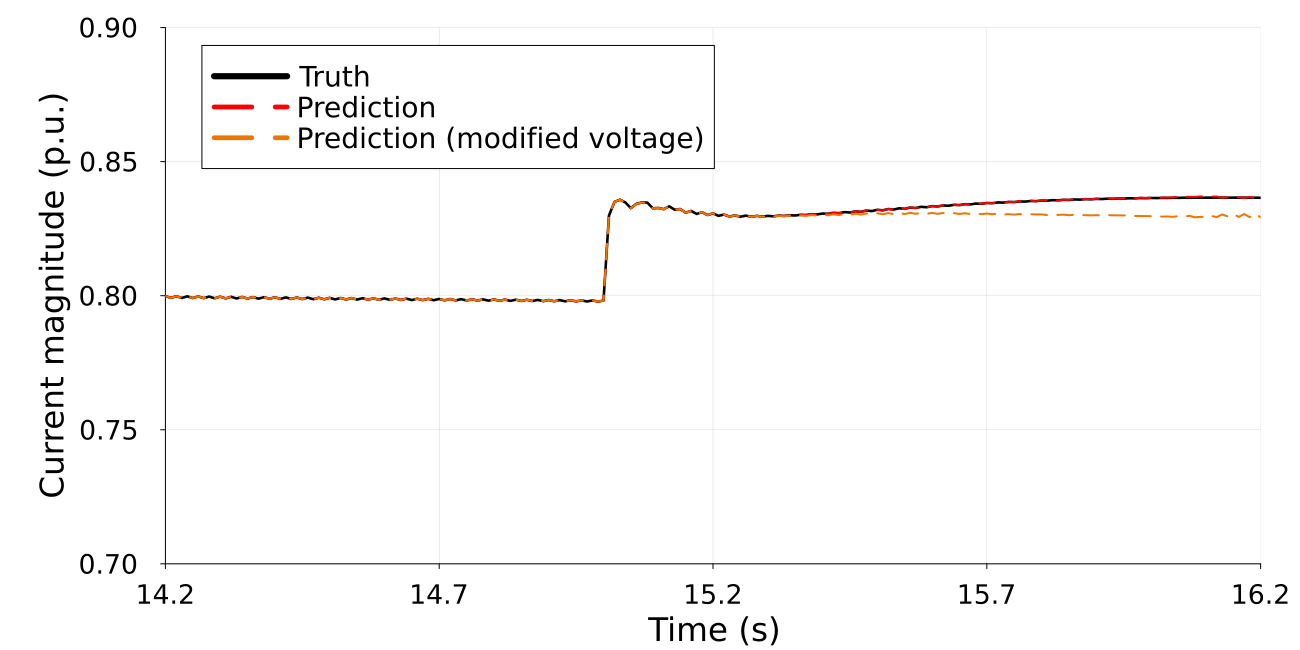}
    \caption{IBR's response learned by operator.}
    \label{fig:ibs response}
\end{figure}

The model's prediction performance can be seen in Table \ref{tab:9bus_local_models}, the mean current RMSE is in $10^{-5}$ magnitude, and the comparison of the predicted and ground-truth injected current of one sample can be observed in Fig. \ref{fig:ibs response}.
\begin{table}[!t]
    \centering
    \caption{$9$-bus local models with prescribed terminal voltage.}
    \label{tab:9bus_local_models}
    \begin{tabular}{llcc}
        \hline
        Model & Split
        & $|I|$ RMSE (p.u.)
        & $\omega$ RMSE (p.u.) \\
        \hline
        IBR & Training
        & $5.72\times10^{-5}$
        & -- \\

        IBR & Validation
        & $7.99\times10^{-5}$
        & -- \\

        IBR & Test 
        & $8.90\times10^{-5}$
        & -- \\
        \hline
        SG & Training 
        & $3.66\times10^{-5}$
        & $6.38\times10^{-6}$ \\

        SG & Validation 
        & $5.17\times10^{-5}$
        & $6.82\times10^{-6}$ \\

        SG & Test
        & $3.60\times10^{-5}$
        & $9.19\times10^{-6}$ \\
        \hline
    \end{tabular}
\end{table}

To evaluate causality, we compare the current predictions obtained using the original and perturbed terminal bus voltage trajectories at one bus. The initial condition and all other inputs remain unchanged. The perturbed voltage is
$V'(t)=V(t)+\rho(t)$, where
\begin{equation}
    \rho(t)=\begin{cases}
    0&~t< 15.2\\
    \frac{\Delta V}{2}[1-\cos(\pi \frac{t-15.2}{16.2-15.2})]&~15.2\le t \le 16.2\\
    \Delta V & ~ t>16.2
    \end{cases}
\end{equation}
with $\Delta V=0.02+\mathrm{j}\,0.02$~p.u.. The comparison can also be observed in Fig. \ref{fig:ibs response}, where we can notice that the change of voltage after $15.2$ s does not influence the current prediction before $15.2$ s, showing the effectiveness of causality.

\subsubsection{The Linearized SG Model's Accuracy}

\begin{figure}[!t]
    \centering
    \includegraphics[width=0.9\linewidth]{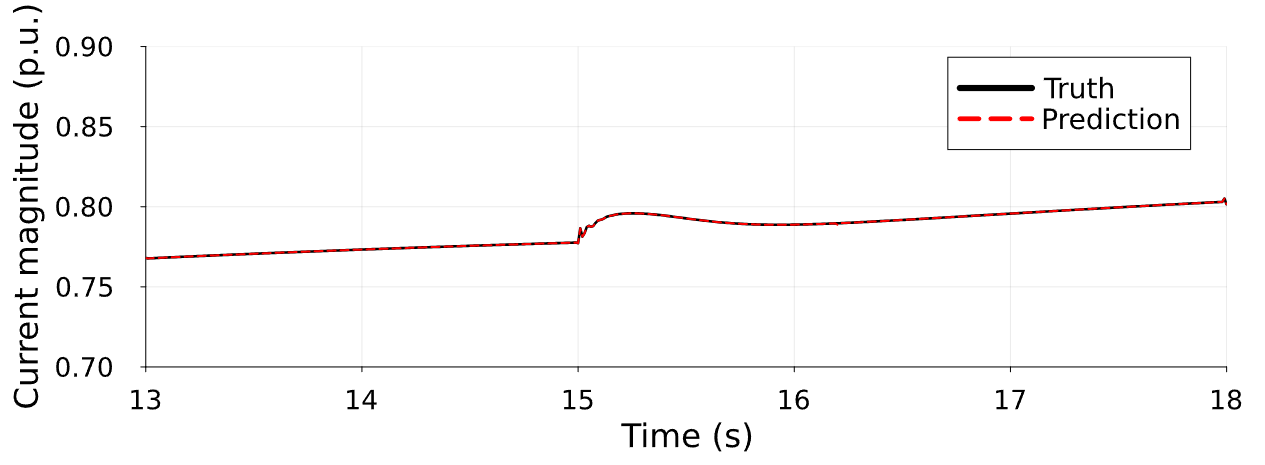}
    \caption{SG current comparison between linearized model and true values.}
    \label{fig:sg_current}
\end{figure}

\begin{figure}[!t]
    \centering
    \includegraphics[width=0.9\linewidth]{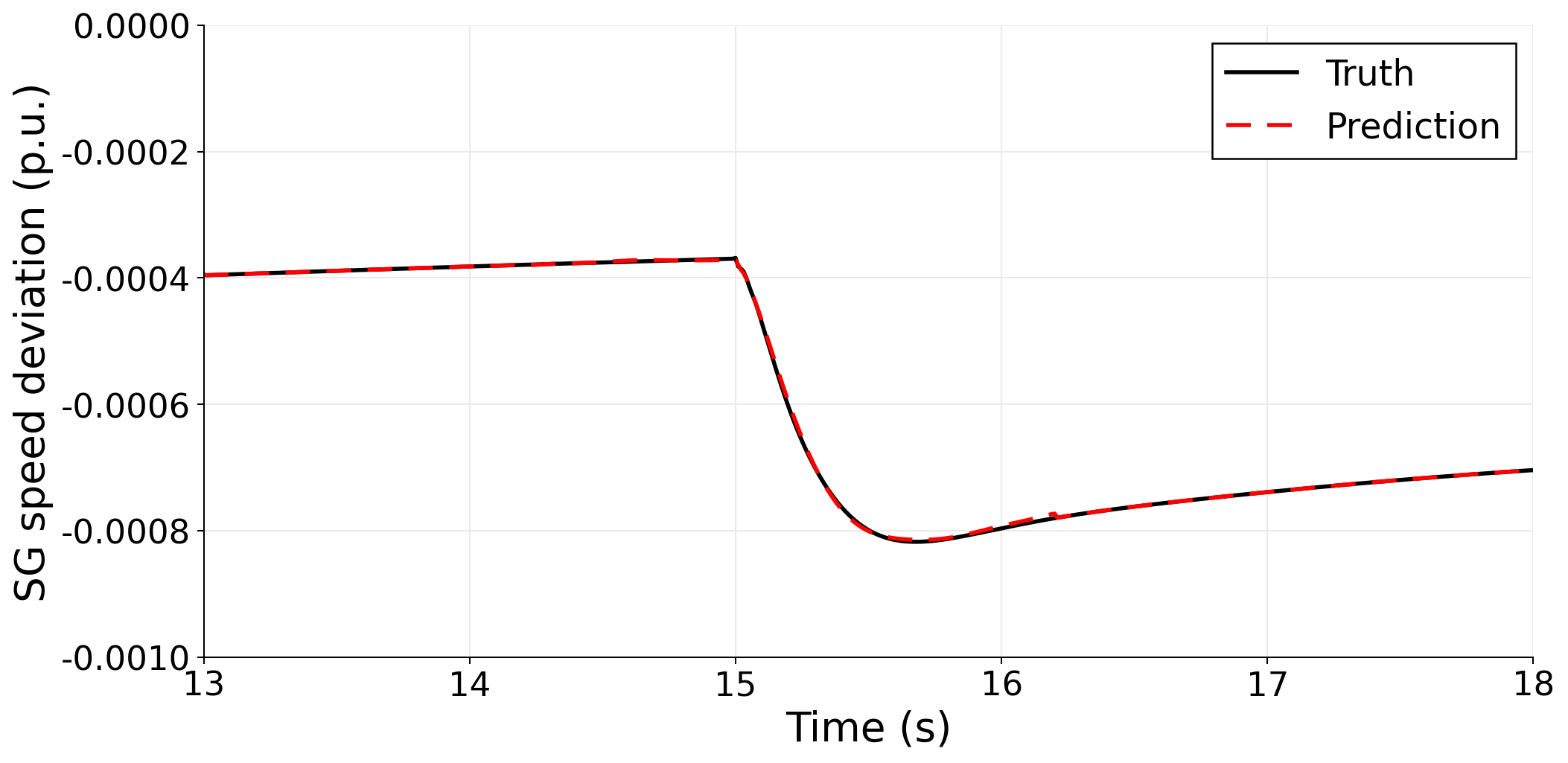}
    \caption{Rotor-speed deviation comparison.}
    \label{fig:omega_comparison}
\end{figure}

For the SG's dynamic response, we use linearized model to represent. We compared the true and predicted current injected to terminal bus for each case and the Mean current RMSE can be observed in Table \ref{tab:9bus_local_models}, where the current RMSE is in $10^{-5}$ magnitude and rotor angular speed deviation RMSE is in $10^{-6}$ magnitude. One current comparison can be observed in Fig. \ref{fig:sg_current}. And the rotor-speed deviation comparison can be seen in Fig. \ref{fig:omega_comparison}.

\subsubsection{Composition Framework Performance}

\begin{figure}[!t]
    \centering
    \includegraphics[width=0.9\linewidth]{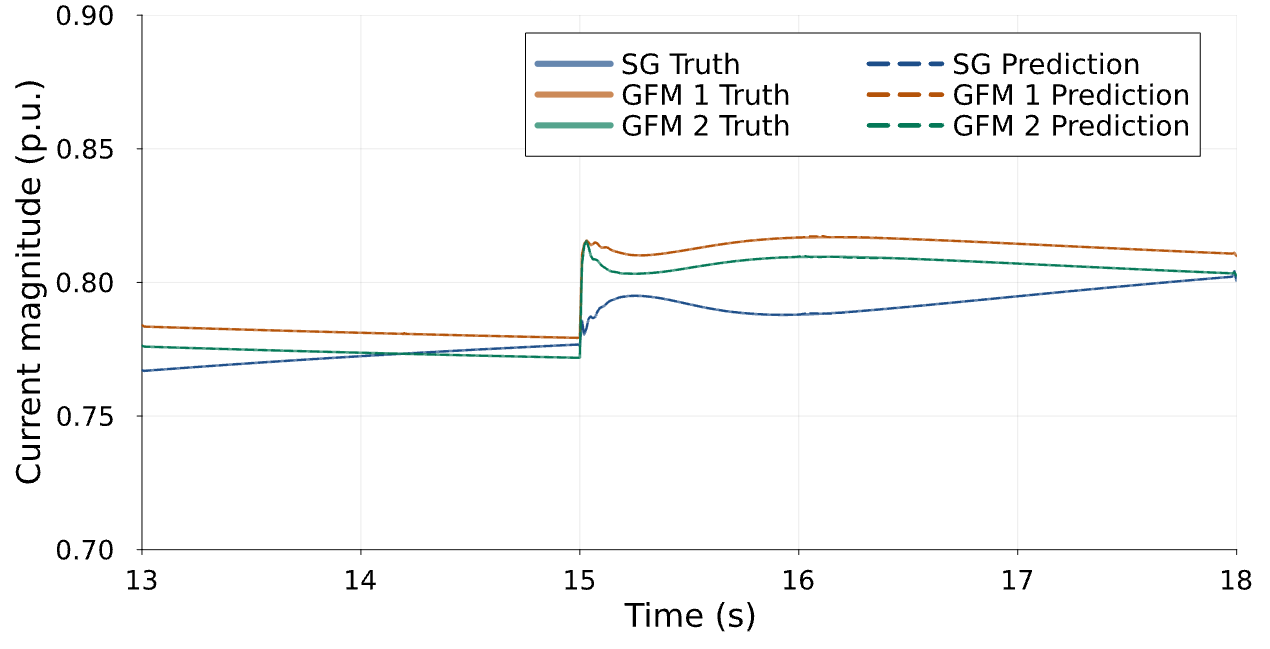}
    \caption{Current comparison from the composition framework.}
    \label{fig:current_comparison_composite}
\end{figure}

\begin{figure}[!t]
    \centering
    \includegraphics[width=0.9\linewidth]{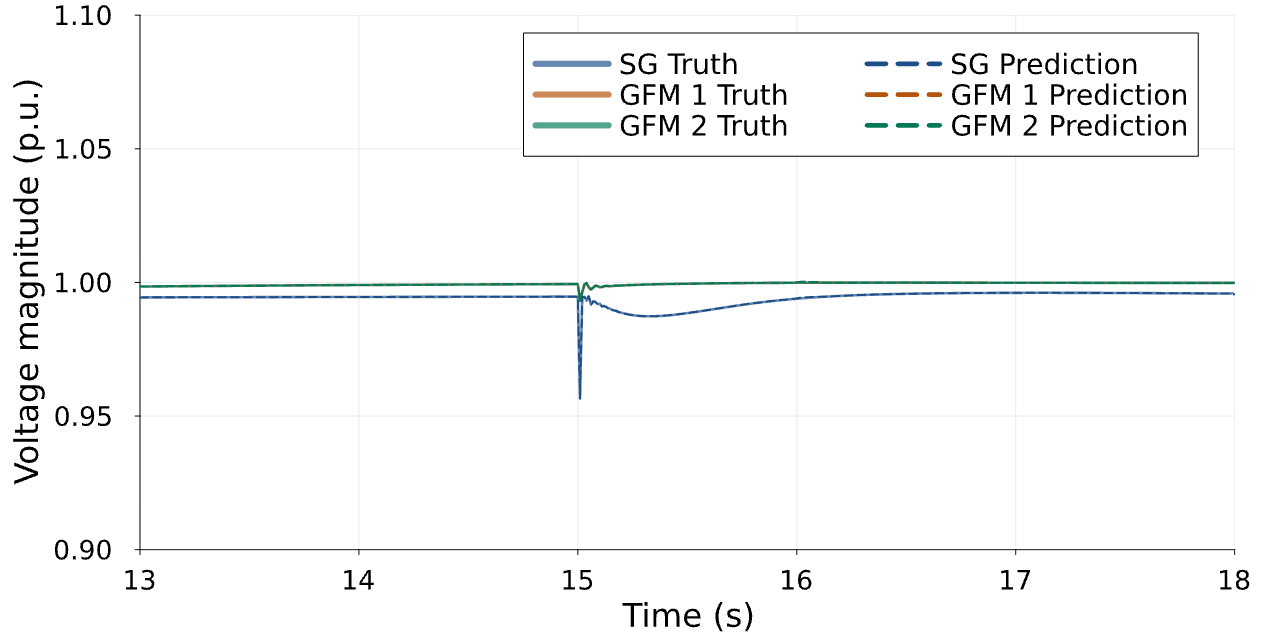}
    \caption{Voltage comparison from the composition framework.}
    \label{fig:voltage_comparison_composite}
\end{figure}

The terminal bus voltage trajectories are unknown unless a time-domain simulation is conducted. In our work, a composition framework is formulated where the learned operator captures the local IBR's dynamic response and linearized SG model to represent its dynamic response. Given an initial condition and load disturbance, the terminal bus voltage and injected current trajectories are solved with Newton iteration. We evaluate this approach in all validation and test cases and the results can be seen from Table \ref{tab:composite_validation}. The RMSE of voltage and current are both in $10^{-5}$ magnitude except for SG current magnitude prediction, which is in $10^{-4}$ magnitude. Besides, the composition brings larger current prediction error compared with the situation when terminal bus voltage is known, and all cases converge with at most two iterations per time step. The predicted voltage and current trajectories compared to ground-truth value can be observed in Fig. \ref{fig:current_comparison_composite} and Fig. \ref{fig:voltage_comparison_composite}.
\begin{table}[!t]
\centering
\caption{Prediction accuracy of voltage and current in the composition framework.}
\label{tab:composite_validation}
\begin{tabular}{lcc}
\hline
Component & $|V|$ RMSE (p.u.) & $|I|$ RMSE (p.u.) \\
\hline
SG   & $6.52\times 10^{-5}$ & $1.12\times 10^{-4}$ \\
GFM 1 & $8.34\times 10^{-5}$ & $9.39\times 10^{-5}$ \\
GFM 2 & $8.46\times 10^{-5}$ & $7.72\times 10^{-5}$ \\
\hline
\end{tabular}
\end{table}

\begin{figure}[!t]
    \centering
    \includegraphics[width=0.9\linewidth]{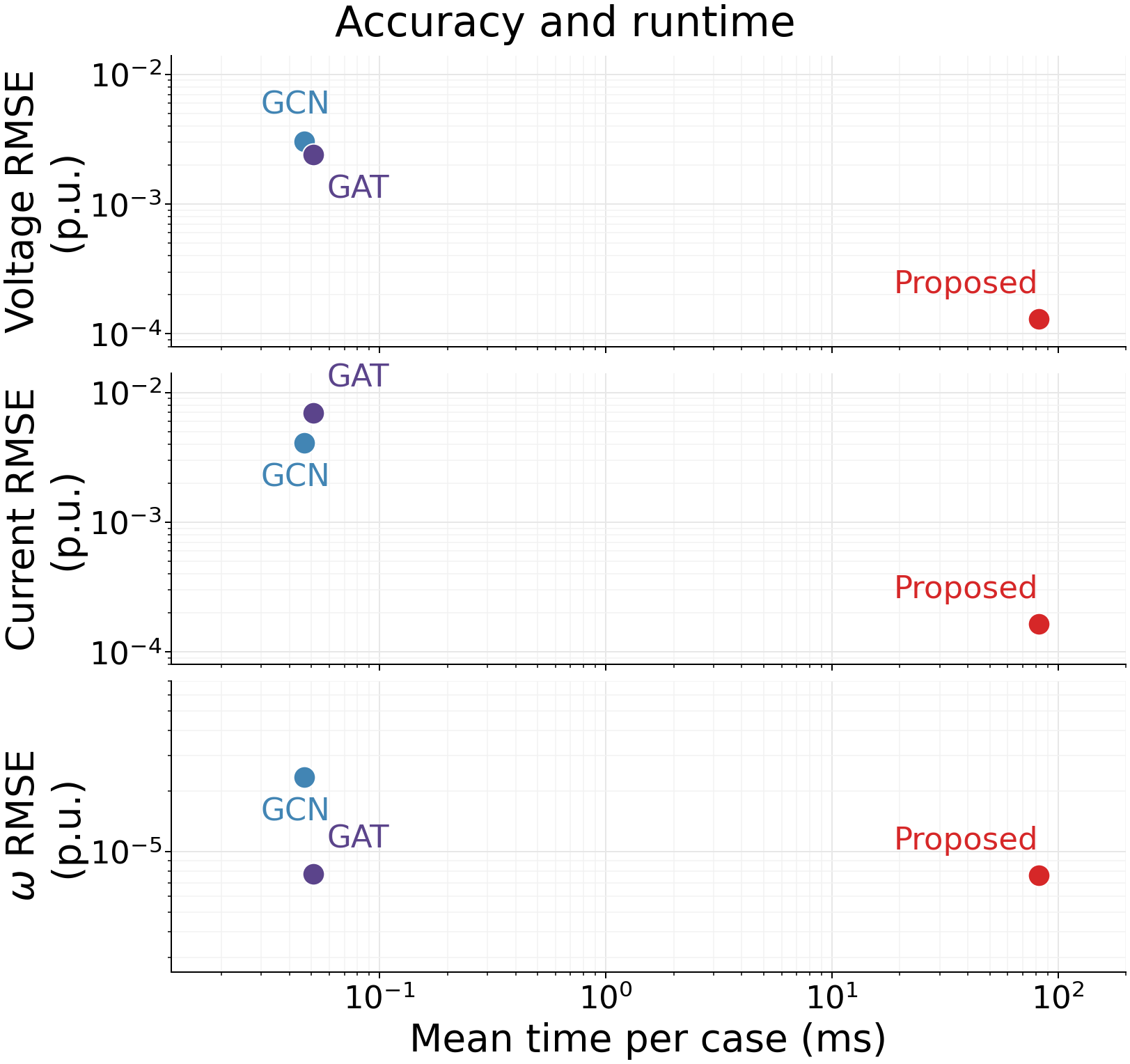}
    \caption{Voltage and current prediction accuracy and time comparison among different methods.}
    \label{fig:voltage_current_time_comparison}
\end{figure}

Our proposed composition approach is furthermore compared with GCN \cite{gu2023multi}, \cite{yamashita2023predicting} and GAT \cite{brody2021attentive}, \cite{yamashita2024predicting}, where the nodal and edge features are fed into an edge-conditional convolutional layer first, followed by several graph convolutional layers and the attention mechanism here is to update the edge weights dynamically through the hidden layer output, while the GCN keeps the edge weights static. They are also trained on the same training dataset and evaluated in the validation and test cases. The RMSE and time comparison of our method, GCN and GAT are shown in Fig. \ref{fig:voltage_current_time_comparison}. We can notice our proposed method has the best voltage, current, and rotor angular speed deviation prediction accuracy, achieving an order-of-magnitude reduction in current and voltage RMSE compared with GCN and GAT, but solving each case takes longer time due to iteration.

\subsection{IEEE 39-bus system}

\begin{figure}[!t]
\centering
\includegraphics[width=\columnwidth]{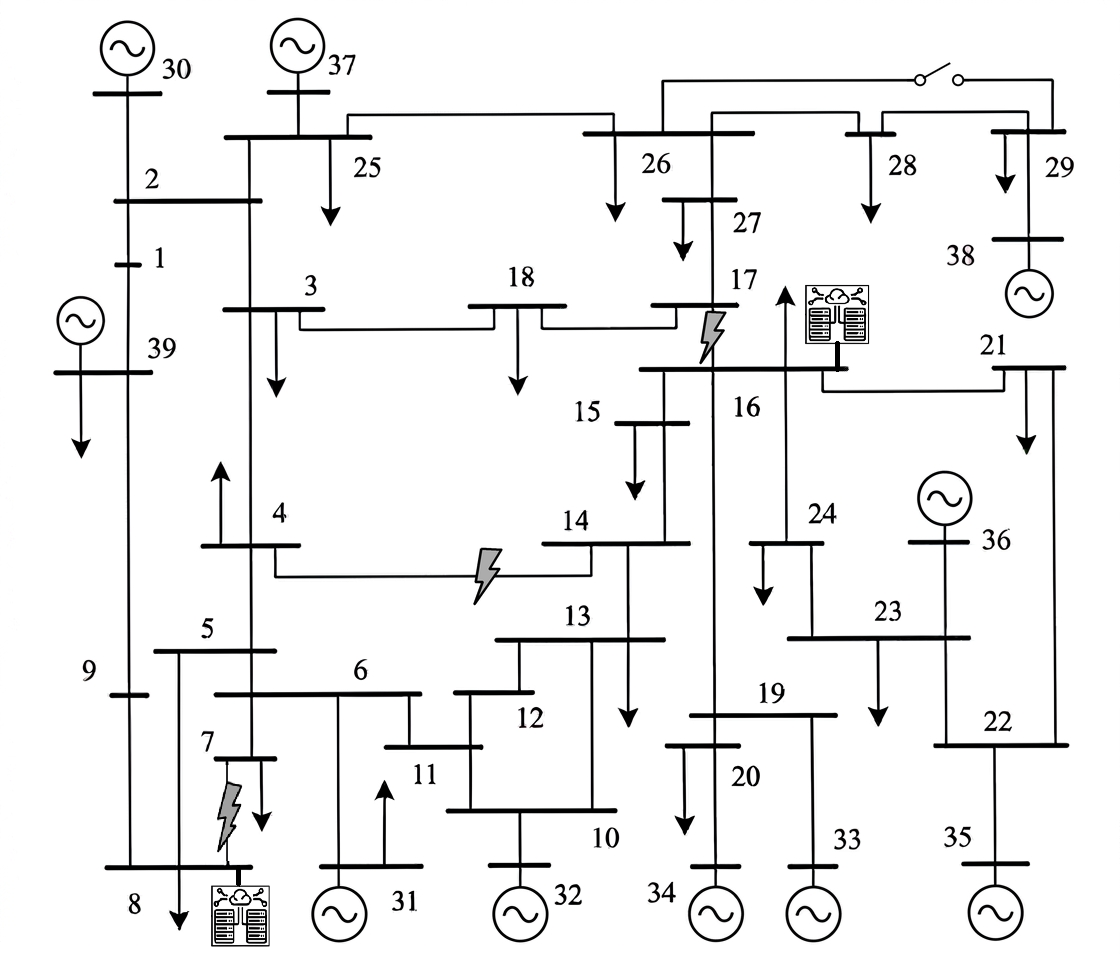}
\caption{New England IEEE 39-bus system with DCLs connected at Bus~8 and Bus~16 .}
\label{fig:ieee39}
\end{figure}

The IEEE $39$-bus system includes $10$ SGs and $19$ load buses, which operate at a nominal voltage of $345$\,kV and a frequency of $60$\,Hz. Generator~$2$, connected to Bus~$31$, serves as the slack bus, while the remaining nine generators are distributed across the network. To model the integration of a large-scale data center into the power network, the two data center loads (DCLs) are connected at Bus~$8$ and Bus~$16$ alongside the existing conventional load, as illustrated in Fig.~\ref{fig:ieee39}. The DCLs have a constant server load modeled as a wye-connected load ($120$\,MW), a cooling system modeled as an induction machine squirrel-cage motor ($\sim$$65$\,MW). Voltage dependent IT equipment modeled as a ZIP dynamic load ($40$\,MW). An UPS charging load ($10$\,MW), which gives a total DCL capacity of approximately $235$\,MW. The remaining conventional load at Bus~$8$ and Bus~$16$  active power are $287$ \,MW and $99$ \,MW, the reactive power are $120$ \,MVAr and $19.03$ \,MVAr, respectively, stay permanently connected and are not part of the switching mechanism. A total of $40$ simulation cases were generated with disturbance being applied at $10$ s, which include $1$ line-trip case, $9$ three-phase-to-ground fault cases, and $30$ single load increase cases. The fault occurs at buses $8$, $14$, and $16$, duration is selected among $80$ ms, $100$ ms, and $150$ ms. The faulted phase-to-neutral resistance and neutral-to-ground resistance are both $0.001~\Omega$. Predictions use a $10$ ms output grid, and are applied to $9$ - $13$ s time window. The plots in the $39$-bus system use the time horizon of $8$ - $20$ s, which is extended from the prediction time window.

\subsubsection{DCL Operator and Hybrid SG Model Accuracy}

\begin{figure}[!t]
    \centering
    \includegraphics[width=1.0\linewidth]{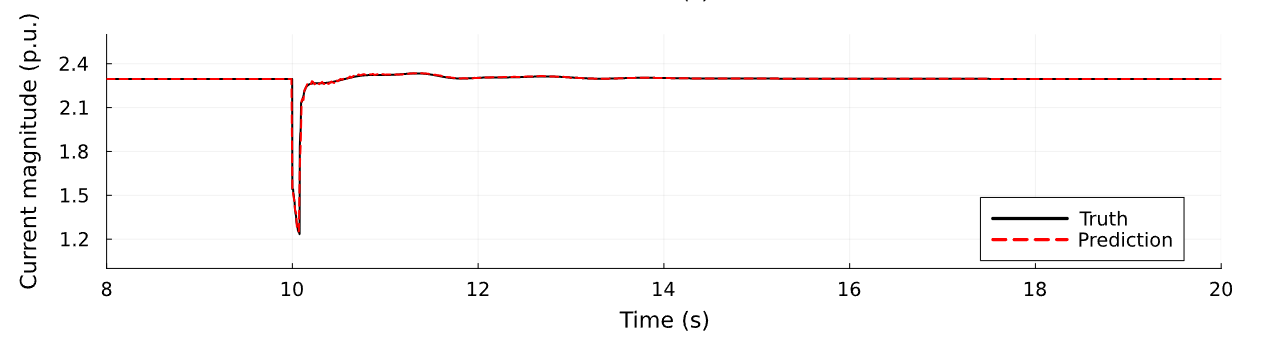}
    \caption{Current comparison between prediction and true values for DCL.}
    \label{fig:current_comparison_DCL}
\end{figure}

\begin{figure}[!t]
    \centering
    \includegraphics[width=1.0\linewidth]{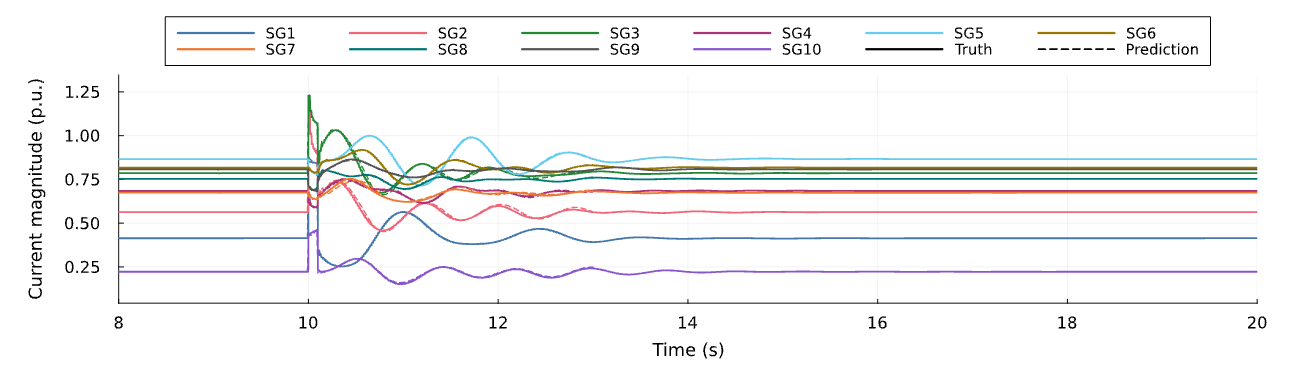}
    \caption{Current comparison for hybrid SG models.}
    \label{fig:sg_current_39_bus_system}
\end{figure}

Two operators are used to learn the DCL and SG dynamic response, where generator $1$ is selected with operator learning and the rest SGs are represented with linearized model. The input dimension to branch network is $806$ and $831$ for DCL operator and SG operator respectively. The performance of DCL and SG dynamic response prediction can be seen in Table \ref{tab:39bus_component_accuracy}. One prediction sample can be observed in Fig. \ref{fig:current_comparison_DCL}. The comparison between SG dynamic response prediction and ground-truth trajectories can be seen in Fig. \ref{fig:sg_current_39_bus_system}, where the predictions are plotted by dashed lines.
\begin{table}[!t]
    \centering
    \caption{$39$-bus component models with prescribed terminal voltage.}
    \label{tab:39bus_component_accuracy}
    \begin{tabular}{llccccc}
        \hline
        Model & Split & $|I|$ RMSE (p.u.)
        & $\omega$ RMSE (p.u.) \\
        \hline
        DCL & Training 
        & $1.38\times10^{-3}$
        & -- \\

        DCL & Validation
        & $7.05\times10^{-3}$
        & -- \\

        DCL & Test 
        & $5.41\times10^{-3}$
        & -- \\
        \hline
        SG & Training 
        & $1.76\times10^{-3}$ 
        & $2.98\times10^{-5}$ \\

        SG & Validation
        & $5.18\times10^{-3}$ 
        & $8.28\times10^{-5}$ \\

        SG & Test
        & $3.98\times10^{-3}$ 
        & $6.35\times10^{-5}$ \\
        \hline
    \end{tabular}
\end{table}

\subsubsection{Composition Framework Accuracy and Computational Efficiency}

\begin{figure}[!t]
    \centering
    \includegraphics[width=1.0\linewidth]{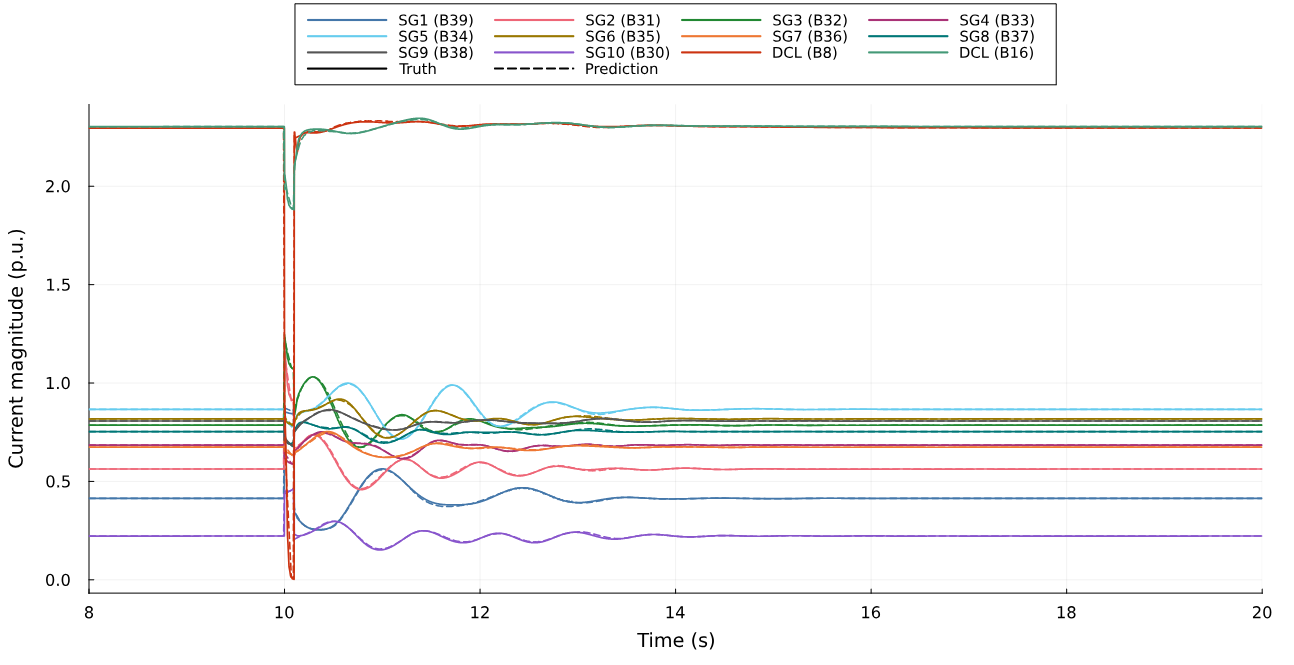}
    \caption{Current comparison between prediction and true values from composition method in $39$-bus system.}
    \label{fig:current_comparison_composite_39_bus_system}
\end{figure}

\begin{figure}[!t]
    \centering
    \includegraphics[width=1.0\linewidth]{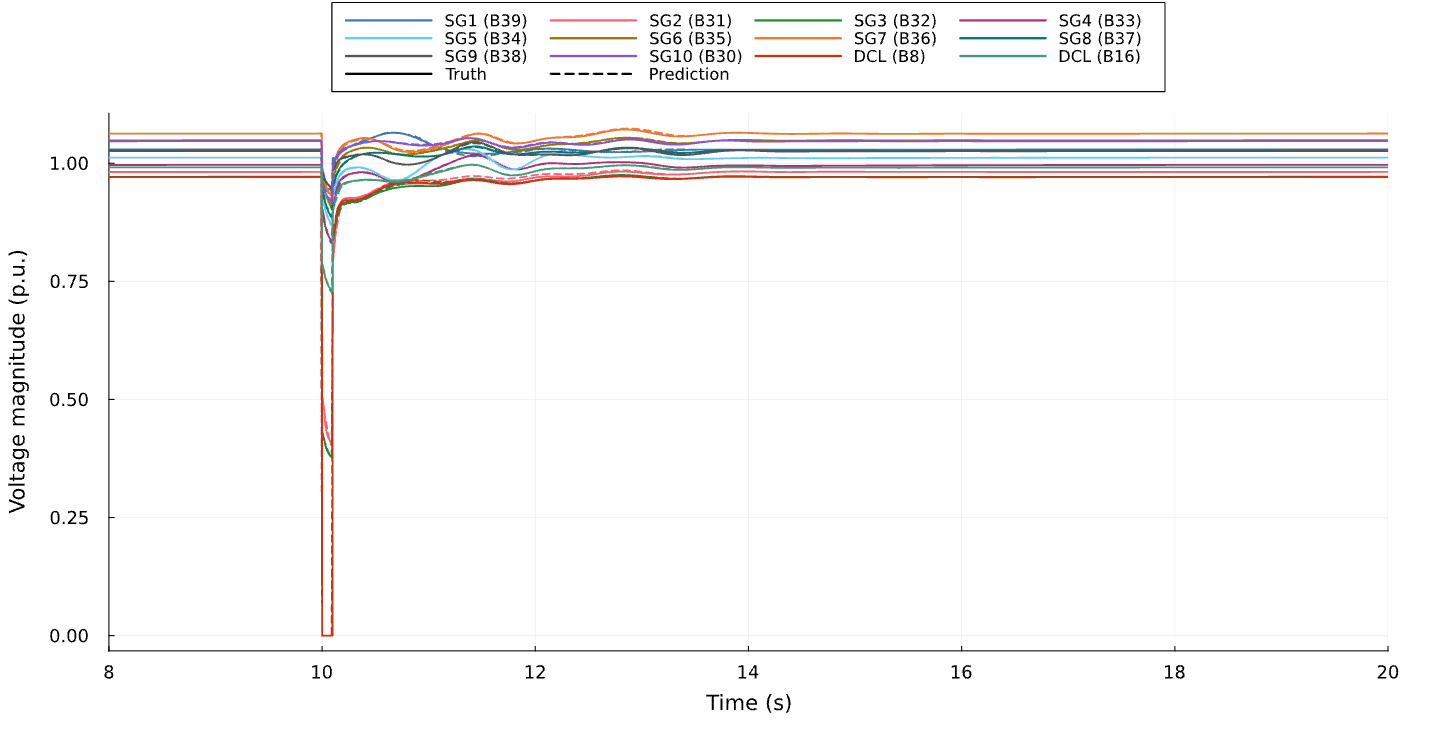}
    \caption{Voltage comparison between prediction and true values from composition method in $39$-bus system.}
    \label{fig:voltage_comparison_composite_39_bus_system}
\end{figure}

For all the validation and test cases, the composition method is used to predict the terminal bus voltage and current trajectories. The results are saved in Table \ref{tab:composite_validation_39_bus_system}, the RMSE of voltage and current for SG and DCL are both in $10^{-3}$ magnitude, which is also larger than the current prediction error when the terminal bus voltage is provided. And one current result visualization can be found in Fig. \ref{fig:current_comparison_composite_39_bus_system}, where the corresponding voltage trajectory comparison is shown in Fig. \ref{fig:voltage_comparison_composite_39_bus_system}.
\begin{table}[!t]
\centering
\caption{Prediction accuracy of terminal bus voltage and current in the composition framework for $39$-bus system.}
\label{tab:composite_validation_39_bus_system}
\begin{tabular}{lcc}
\hline
Component & $|V|$ RMSE (p.u.) & $|I|$ RMSE (p.u.) \\
\hline
SG & $5.28\times10^{-3}$ & $9.43\times10^{-3}$ \\
DCL & $2.52\times10^{-3}$ & $7.25\times10^{-3}$ \\
\hline
\end{tabular}
\end{table}

\begin{figure}[!t]
    \centering
    \includegraphics[width=0.9\linewidth]{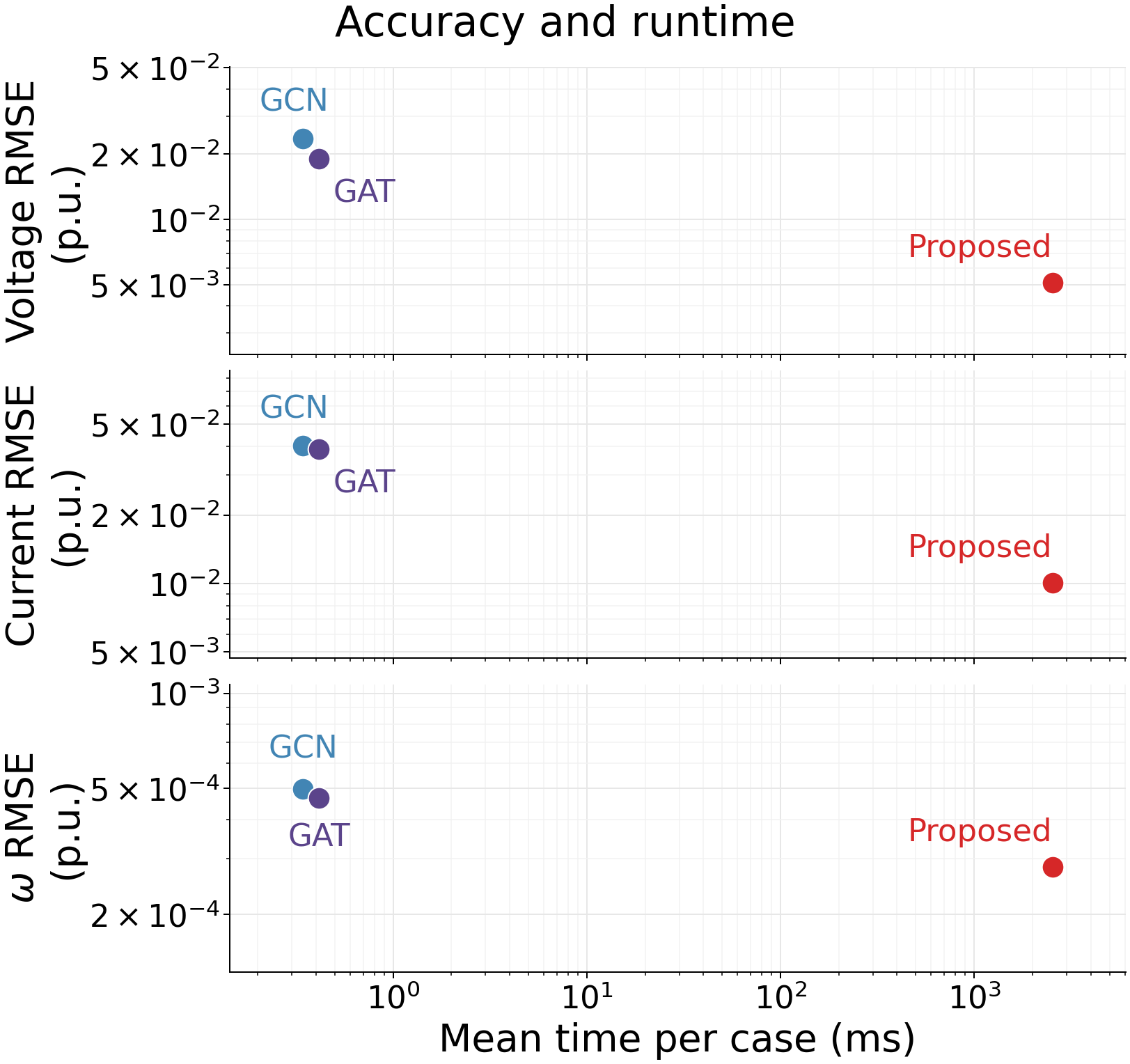}
    \caption{Voltage and current prediction accuracy and time comparison among different methods in $39$-bus system.}
    \label{fig:voltage_current_time_comparison_39_bus_system}
\end{figure}

Our proposed method is also compared with graph learning based methods of GCN and GAT, where the prediction accuracy of voltage and current and computation time are illustrated in Fig. \ref{fig:voltage_current_time_comparison_39_bus_system}. Our proposed method achieves a higher voltage, current, and rotor angular speed deviation prediction accuracy, while it still takes longer time for solving each case.

\subsubsection{Generalization Capability Evaluation}

\begin{figure}[!t]
    \centering
    \includegraphics[width=0.9\linewidth]{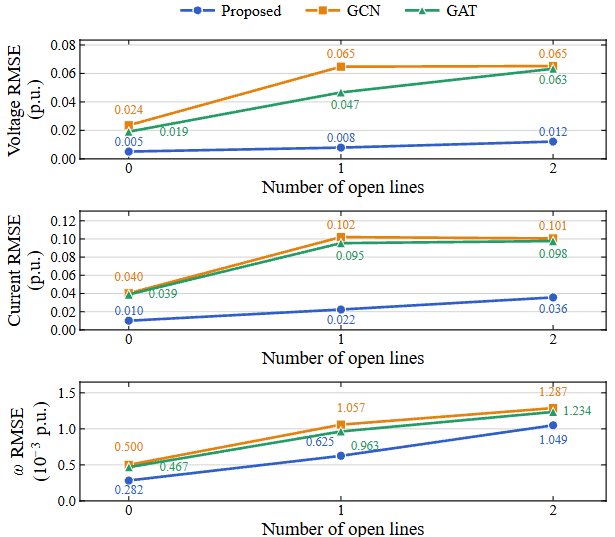}
    \caption{Generalization comparison among three methods.}
    \label{fig:generalization_comparison}
\end{figure}

To compare those methods' generalization capability, more data are collected under six unseen topologies with three one-line open topologies and three two-lines open topologies in the IEEE $39$-bus system, and the details can be found in Table \ref{tab:open_topologies}. Each has three $100$ ms fault disturbance at Bus 8, 14, and 16, applied at $10$ s. The methods need to predict the voltage and current trajectories in the unseen topologies without re-training. The voltage, current, and rotor speed angular deviation prediction results are shown in Fig. \ref{fig:generalization_comparison}, where our proposed composition method has the best voltage, current, and rotor angular speed deviation prediction accuracy under base topology and unseen topologies, which shows a better generalization capability. In one-line open topology, the voltage, current, and rotor speed angular deviation have an improvement of $83.0\%$, $76.8\%$, and $35.1\%$ compared with best result in graph learning methods, while in two-lines open topology, the voltage, current, and rotor speed angular deviation have an improvement of $81.0\%$, $63.3\%$ and $15.0\%$.
\begin{table}[!t]
    \centering
    \caption{Unseen topologies.}
    \label{tab:open_topologies}
    \begin{tabular}{ll}
        \hline
        Topology & Disconnected branches \\
        \hline
        N1\_01 & Bus 2--Bus 25 \\
        N1\_02 & Bus 4--Bus 14 \\
        N1\_03 & Bus 16--Bus 24 \\
        N2\_01 & Bus 1--Bus 2; Bus 17--Bus 27 \\
        N2\_02 & Bus 3--Bus 18; Bus 23--Bus 24 \\
        N2\_03 & Bus 2--Bus 25; Bus 16--Bus 24 \\
        \hline
    \end{tabular}
\end{table}

\section{Conclusion and discussion}

In this paper, a composition framework using Newton iteration is proposed where the causality-aware DeepONet is trained locally to learn the dynamic response of GFM IBR and data center load, which excludes the topology information. Synchronous generator dynamic response can be represented by linearized model or learned by operator. Then the learned models are composed under a specific topology and the input and output can be predicted through model and network algebraic constraints. Our proposed method is compared with GCN and GAT in IEEE $9$-bus and $39$-bus systems, and our method achieves a higher voltage, current, and rotor angular speed deviation prediction accuracy. Besides, our proposed method also shows a better generalization capability, where a higher voltage, current, and rotor angular speed deviation prediction accuracy is obtained in unseen topologies. In the future work, this composition framework will be directly embedded in TR problem to ensure the dynamic safety of obtained steady state under disturbances.

\appendix

The single complete non-linear model can be represented as
\begin{align}
&\frac{d\mathbf{x}_i(t)}{dt}=f_i(\mathbf{x}_i(t),\mathbf{v}_i(t), P_{\text{ref},i},V_{\text{ref},i};\boldsymbol{\mu}_i)\\
&\mathbf{i}_i(t)=h_i(\mathbf{x}_i(t),\mathbf{v}_i(t);\boldsymbol{\mu}_i)
\end{align}
where $\mathbf{v}_i(t)$ is the terminal bus voltage, $\mathbf{i}_i(t)$ is current injected to connected bus. $\boldsymbol{\mu}_i$ contains all the machine, AVR, PSS, and governor parameters. $\mathbf{x}_i$ is a generator $i$ state vector that can be represented as
\begin{equation}
\mathbf{x}_i =
\begin{bmatrix}
\mathbf{x}_m^\top & \mathbf{x}_{\text{AVR}}^\top & \mathbf{x}_{\text{PSS}}^\top & \mathbf{x}_{\text{g}}^\top 
\end{bmatrix}^{\top}
\label{eq:state}
\end{equation}
which includes the state vector, AVR state, PSS state, and governor state.

Let $\mathbf{x}_i(0)$ denote the state at equilibrium condition satisfying 
\begin{equation}
    \frac{d\mathbf{x}_i(0)}{dt}=\mathbf{0}
\end{equation}

Define the state deviation as
\begin{align}
    \Delta \mathbf{x}_i(t)=&\mathbf{x}_i(t)-\mathbf{x}_i(0)\\
    \Delta \mathbf{v}_i(t)=&\mathbf{v}_i(t)-\mathbf{v}_i(0)\\
    \Delta P_{\text{ref},i}(t)=&P_{\text{ref},i}(t)-P_{\text{ref},i}(0)\\
    \Delta V_{\text{ref},i}(t)=&V_{\text{ref},i}(t)-V_{\text{ref},i}(0)\\
    \Delta \mathbf{i}_i(t)=&\mathbf{i}_i(t)-\mathbf{i}_i(0)
\end{align}

A first-order Taylor expansion around initial equilibrium point gives
\begin{align}
    \frac{d\Delta \mathbf{x}_i(t)}{dt}=&\mathbf{A}_i\Delta\mathbf{x}_i(t)+\mathbf{B}_{\mathbf{v},i}\Delta \mathbf{v}_i(t)\notag\\
    +&\mathbf{B}_{P,i}\Delta P_{\text{ref},i}(t)+\mathbf{B}_{V,i}\Delta V_{\text{ref},i}(t)\\  
    \Delta \mathbf{i}_i(t)=&\mathbf{C}_{I,i}\Delta\mathbf{x}_i(t)+\mathbf{D}_{I,i}\Delta\mathbf{v}_i(t)
\end{align}
where
\begin{align}
    \mathbf{A}_i=&\left.\frac{\partial f_i}{\partial \mathbf{x}_i} \right|_{0},\quad
    \mathbf{B}_{\mathbf{v},i}=\left.\frac{\partial f_i}{\partial  \mathbf{v}_i} 
    \right|_{0}\\
    \mathbf{B}_{P,i}=&\left.\frac{\partial f_i}{\partial P_{\text{ref},i}} 
    \right|_{0},\quad
    \mathbf{B}_{V,i}=\left.\frac{\partial f_i}{\partial V_{\text{ref},i}} 
    \right|_{0}\\
    \mathbf{C}_{I,i}=&\left.\frac{\partial h_i}{\partial \mathbf{x}_i} \right|_{0},\quad
    \mathbf{D}_{I,i}=\left.\frac{\partial h_i}{\partial v_i} 
    \right|_{0}
\end{align}

Once the above matrices are calculated, they will remain constant in the whole time horizon. 

The corresponding state response can be expressed as
\begin{align}
    \Delta\mathbf{x}_i(t)=&\int_0^t e^{\mathbf{A}_i(t-\tau)}(\mathbf{B}_{\mathbf{v},i}\Delta \mathbf{v}_i(\tau)\notag\\
    +&\mathbf{B}_{P,i}\Delta P_{\text{ref},i}(\tau)+\mathbf{B}_{V,i}\Delta V_{\text{ref},i}(\tau))d\tau
\end{align}
and the approximated linearized state and current response can be represented as
\begin{align}
    \hat{\mathbf{x}}_i(t)=&\mathbf{x}_i(0)+\Delta\mathbf{x}_i(t)\\
    \hat{\mathbf{i}}_i(t)=&\mathbf{i}_i(0)+\mathbf{C}_{I,i}\Delta\mathbf{x}_i(t)+\mathbf{D}_{I,i}\Delta\mathbf{v}_i(t)
\end{align}
where $\mathbf{i}_i(0)$ is the initial current at equilibrium condition.

\bibliographystyle{IEEEtran}
\bibliography{ref}

@article{fisher2008optimal,
  title={Optimal transmission switching},
  author={Fisher, Emily B and O'Neill, Richard P and Ferris, Michael C},
  journal={IEEE transactions on power systems},
  volume={23},
  number={3},
  pages={1346--1355},
  year={2008},
  publisher={IEEE}
}

@article{eso2019technical,
  title={Technical report on the events of 9 August 2019},
  author={{National Grid ESO}},
  journal={National Grid ESO Warwick, UK},
  year={2019}
}

@article{wu2023transient,
  title={Transient stability-constrained unit commitment using input convex neural network},
  author={Wu, Tao and Wang, Jianhui},
  journal={IEEE Transactions on Neural Networks and Learning Systems},
  volume={35},
  number={11},
  pages={16023--16035},
  year={2023},
  publisher={IEEE}
}

@article{karampinis2027neural,
  title={Neural operators for power systems: A physics-informed framework for modeling power system components},
  author={Karampinis, Ioannis and Ellinas, Petros and Vorwerk, Johanna and Chatzivasileiadis, Spyros},
  journal={Electric Power Systems Research},
  volume={263},
  pages={113755},
  year={2027},
  publisher={Elsevier}
}

@article{stiasny2024pinnsim,
  title={PINNSim: A simulator for power system dynamics based on Physics-Informed Neural Networks},
  author={Stiasny, Jochen and Zhang, Baosen and Chatzivasileiadis, Spyros},
  journal={Electric Power Systems Research},
  volume={235},
  pages={110796},
  year={2024},
  publisher={Elsevier}
}

@article{moya2023approximating,
  title={On approximating the dynamic response of synchronous generators via operator learning: A step towards building deep operator-based power grid simulators},
  author={Moya, Christian and Lin, Guang and Zhao, Tianqiao and Yue, Meng},
  journal={arXiv preprint arXiv:2301.12538},
  year={2023}
}

@article{liu2022causality,
  title={A causality-deeponet for causal responses of linear dynamical systems},
  author={Liu, Lizuo and Nath, Kamaljyoti and Cai, Wei},
  journal={arXiv preprint arXiv:2209.08397},
  year={2022}
}

@article{chen1995universal,
  title={Universal approximation to nonlinear operators by neural networks with arbitrary activation functions and its application to dynamical systems},
  author={Chen, Tianping and Chen, Hong},
  journal={IEEE transactions on neural networks},
  volume={6},
  number={4},
  pages={911--917},
  year={1995},
  publisher={IEEE}
}

@article{sun2023deepgraphonet,
  title={Deepgraphonet: A deep graph operator network to learn and zero-shot transfer the dynamic response of networked systems},
  author={Sun, Yixuan and Moya, Christian and Lin, Guang and Yue, Meng},
  journal={IEEE Systems Journal},
  volume={17},
  number={3},
  pages={4360--4370},
  year={2023},
  publisher={IEEE}
}

@article{anderson2020strong,
  title={Strong mixed-integer programming formulations for trained neural networks},
  author={Anderson, Ross and Huchette, Joey and Ma, Will and Tjandraatmadja, Christian and Vielma, Juan Pablo},
  journal={Mathematical Programming},
  volume={183},
  number={1},
  pages={3--39},
  year={2020},
  publisher={Springer}
}

@article{zhang2025modeling,
  title={Modeling and integrating frequency security constraints in generation portfolio optimization for low-inertia grids},
  author={Zhang, Ziyang and Zhang, Ning and Du, Ershun and Teng, Fei and Strbac, Goran and Kang, Chongqing},
  journal={Journal of Modern Power Systems and Clean Energy},
  volume={13},
  number={6},
  pages={1854--1870},
  year={2025},
  publisher={SGEPRI}
}

@article{kingma2014adam,
  title={Adam: A method for stochastic optimization},
  author={Kingma, Diederik P and Ba, Jimmy},
  journal={arXiv preprint arXiv:1412.6980},
  year={2014}
}

@article{heidarifar2016network,
  author  = {Heidarifar, Majid and Ghasemi, Hassan},
  title   = {A Network Topology Optimization Model Based on Substation and Node-Breaker Modeling},
  journal = {IEEE Transactions on Power Systems},
  volume  = {31}, number = {1}, pages = {247--255}, year = {2016},
  doi     = {10.1109/TPWRS.2015.2399473}
}

@inproceedings{chen1998optimal,
  author    = {Chen, L. and Tada, Y. and Okamoto, H. and Tanabe, R. and Mitsuma, H.},
  title     = {Optimal reconfiguration of transmission systems with transient stability constraints},
  booktitle = {POWERCON '98. 1998 International Conference on Power System Technology},
  volume    = {2},
  pages     = {1346--1350},
  address   = {Beijing, China},
  year      = {1998},
  doi       = {10.1109/ICPST.1998.729305}
}

@inproceedings{chen2000reconfiguration,
  author    = {Chen, L. and Tozyo, H. and Tada, Y. and Okamoto, H. and Tanabe, R.},
  title     = {Reconfiguration of transmission systems with transient stability constraints},
  booktitle = {2000 IEEE Power Engineering Society Winter Meeting},
  volume    = {2},
  pages     = {1320--1324},
  address   = {Singapore},
  year      = {2000},
  doi       = {10.1109/PESW.2000.850145}
}

@article{le2026physics,
  title={Physics-Guided Dimension Reduction for Simulation-Free Operator Learning of Stiff Differential-Algebraic Systems},
  author={Le, Huy Hoang and Wang, Haoguang and Moya, Christian and Netto, Marcos and Lin, Guang},
  journal={arXiv preprint arXiv:2604.19930},
  year={2026}
}

@inproceedings{murzakhanov2022neural,
  author    = {Ilgiz Murzakhanov and Andreas Venzke and George S. Misyris and Spyros Chatzivasileiadis},
  title     = {Neural Networks for Encoding Dynamic Security-Constrained Optimal Power Flow},
  booktitle = {11th Bulk Power Systems Dynamics and Control Symposium (IREP)},
  year      = {2022},
  url       = {https://arxiv.org/abs/2003.07939}
}

@article{garcia2025tscopf,
  author  = {Manuel Garcia and Nicole LoGiudice and Robert Parker and Russell Bent},
  title   = {Transient Stability-Constrained {OPF}: Neural Network Surrogate Models and Pricing Stability},
  journal = {arXiv preprint arXiv:2502.01844},
  year    = {2025},
  url     = {https://arxiv.org/abs/2502.01844}
}

@inproceedings{zhang2024transient,
  author    = {Liyin Zhang and Xu Lu and Gengfeng Li and Zhaohong Bie},
  title     = {Transient Stability Embedded Unit Commitment Using Physical Informed Neural Network},
  booktitle = {2024 IEEE Power \& Energy Society General Meeting (PESGM)},
  pages     = {1--5},
  year      = {2024},
  doi       = {10.1109/PESGM51994.2024.10688605}
}

@article{zhou2023deepopfft,
  author  = {Min Zhou and Minghua Chen and Steven H. Low},
  title   = {{DeepOPF-FT}: One Deep Neural Network for Multiple {AC-OPF} Problems With Flexible Topology},
  journal = {IEEE Transactions on Power Systems},
  volume  = {38},
  number  = {1},
  pages   = {964--967},
  year    = {2023},
  doi     = {10.1109/TPWRS.2022.3217407}
}

@inproceedings{cho2023topology,
  title={Topology-aware piecewise linearization of the AC power flow through generative modeling},
  author={Cho, Young-ho and Zhu, Hao},
  booktitle={2023 North American Power Symposium (NAPS)},
  pages={1--6},
  year={2023},
  organization={IEEE}
}

@article{zhang2026time,
  title={Time-Domain Simulation based on Physics-Informed DeepONet},
  author={Zhang, Pei and Liu, Chenyu and Chu, Zhongda and Cao, Jun and Li, Chendan},
  journal={Energy and AI},
  pages={100838},
  year={2026},
  publisher={Elsevier}
}

@article{moya2023deeponet,
  title={Deeponet-grid-uq: A trustworthy deep operator framework for predicting the power grid’s post-fault trajectories},
  author={Moya, Christian and Zhang, Shiqi and Lin, Guang and Yue, Meng},
  journal={Neurocomputing},
  volume={535},
  pages={166--182},
  year={2023},
  publisher={Elsevier}
}

@article{moya2023dae,
  title={DAE-PINN: a physics-informed neural network model for simulating differential algebraic equations with application to power networks},
  author={Moya, Christian and Lin, Guang},
  journal={Neural Computing and Applications},
  volume={35},
  number={5},
  pages={3789--3804},
  year={2023},
  publisher={Springer}
}

@article{gu2023multi,
  title={Multi-task transient stability assessment of power system based on graph neural network with interpretable attribution analysis},
  author={Gu, Sili and Qiao, Ji and Shi, Wenlong and Yang, Fan and Zhou, Xiang and Zhao, Zixuan},
  journal={Energy Reports},
  volume={9},
  pages={930--942},
  year={2023},
  publisher={Elsevier}
}

@inproceedings{yamashita2023predicting,
  title={Predicting power system voltage health index with PMUs and graph convolutional networks},
  author={Yamashita, Koji and Qin, Jingtao and Yu, Nanpeng and Farantatos, Evangelos and Zhu, Lin},
  booktitle={2023 IEEE Power \& Energy Society General Meeting (PESGM)},
  pages={1--5},
  year={2023},
  organization={IEEE}
}

@article{brody2021attentive,
  title={How attentive are graph attention networks?},
  author={Brody, Shaked and Alon, Uri and Yahav, Eran},
  journal={arXiv preprint arXiv:2105.14491},
  year={2021}
}

@inproceedings{yamashita2024predicting,
  title={Predicting power system frequency health index with PMUs and graph attention networks},
  author={Yamashita, Koji and Yu, Nanpeng and Farantatos, Evangelos and Zhu, Lin},
  booktitle={2024 IEEE International Conference on Communications, Control, and Computing Technologies for Smart Grids (SmartGridComm)},
  pages={353--358},
  year={2024},
  organization={IEEE}
}

@article{zhang2025incorporating,
  title={Incorporating Frequency Security Constraints in Two-Stage Robust Unit Commitment of Integrated Transmission and Distribution System},
  author={Zhang, Rufeng and Chen, Yanjing and Yan, Kefei and Li, Zhengmao and Jiang, Tao and Li, Guoqing and Li, Xue},
  journal={IEEE Transactions on Sustainable Energy},
  year={2025},
  publisher={IEEE}
}

@article{liu2023modeling,
  title={Modeling of frequency security constraints and quantification of frequency control reserve capacities for unit commitment},
  author={Liu, Likai and Hu, Zechun and Wen, Yilin and Ma, Yuxin},
  journal={IEEE Transactions on Power Systems},
  volume={39},
  number={1},
  pages={2080--2092},
  year={2023},
  publisher={IEEE}
}

@article{zhou2023frequency,
  title={Frequency stability-constrained unit commitment: Tight approximation using Bernstein polynomials},
  author={Zhou, Bo and Jiang, Ruiwei and Shen, Siqian},
  journal={IEEE Transactions on Power Systems},
  volume={39},
  number={4},
  pages={5907--5919},
  year={2023},
  publisher={IEEE}
}

@article{tuo2022security,
  title={Security-constrained unit commitment considering locational frequency stability in low-inertia power grids},
  author={Tuo, Mingjian and Li, Xingpeng},
  journal={IEEE Transactions on Power Systems},
  volume={38},
  number={5},
  pages={4134--4147},
  year={2022},
  publisher={IEEE}
}

@article{paturet2020stochastic,
  title={Stochastic unit commitment in low-inertia grids},
  author={Paturet, Matthieu and Markovic, Uros and Delikaraoglou, Stefanos and Vrettos, Evangelos and Aristidou, Petros and Hug, Gabriela},
  journal={IEEE Transactions on Power Systems},
  volume={35},
  number={5},
  pages={3448--3458},
  year={2020},
  publisher={IEEE}
}

@article{zhang2020modeling,
  title={Modeling frequency dynamics in unit commitment with a high share of renewable energy},
  author={Zhang, Ziyang and Du, Ershun and Teng, Fei and Zhang, Ning and Kang, Chongqing},
  journal={IEEE Transactions on Power Systems},
  volume={35},
  number={6},
  pages={4383--4395},
  year={2020},
  publisher={IEEE}
}

@article{su2021deep,
  title={Deep belief network enabled surrogate modeling for fast preventive control of power system transient stability},
  author={Su, Tong and Liu, Youbo and Zhao, Junbo and Liu, Junyong},
  journal={IEEE Transactions on Industrial Informatics},
  volume={18},
  number={1},
  pages={315--326},
  year={2021},
  publisher={IEEE}
}

@article{liu2024frequency,
  title={Frequency nadir constrained unit commitment for high renewable penetration island power systems},
  author={Liu, Xuebo and Fang, Xin and Gao, Ningchao and Yuan, Haoyu and Hoke, Andy and Wu, Hongyu and Tan, Jin},
  journal={IEEE Open Access Journal of Power and Energy},
  volume={11},
  pages={141--153},
  year={2024},
  publisher={IEEE}
}

@article{tayyebi2020frequency,
  title={Frequency stability of synchronous machines and grid-forming power converters},
  author={Tayyebi, Ali and Gro{\ss}, Dominic and Anta, Adolfo and Kupzog, Friederich and D{\"o}rfler, Florian},
  journal={IEEE Journal of Emerging and Selected Topics in Power Electronics},
  volume={8},
  number={2},
  pages={1004--1018},
  year={2020},
  publisher={IEEE}
}

@ARTICLE{7553421,
  author={{IEEE}},
  journal={IEEE Std 421.5-2016 (Revision of IEEE Std 421.5-2005)}, 
  title={{IEEE} Recommended Practice for Excitation System Models for Power System Stability Studies}, 
  year={2016},
  volume={},
  number={},
  pages={1-207},
  doi={10.1109/IEEESTD.2016.7553421}}

@article{tayyebi2019gridformingconverters,
  title={GridFormingConverters: Implementation of grid-forming control techniques in IEEE 9-bus system},
  author={Tayyebi, A and Gro{\ss}, D and Anta, A},
  journal={Git repository},
  year={2019}
}

@book{kundur1994,
  author    = {Kundur, Prabha},
  title     = {Power System Stability and Control},
  publisher = {McGraw-Hill},
  address   = {New York, NY, USA},
  year      = {1994},
  pages     = {1176},
  isbn      = {978-0-07-035958-1},
  series    = {EPRI Power System Engineering Series}
}

@book{krause2013,
  author    = {Krause, Paul C. and Wasynczuk, Oleg and
               Sudhoff, Scott D. and Pekarek, Steven D.},
  title     = {Analysis of Electric Machinery and Drive Systems},
  edition   = {3rd},
  publisher = {Wiley-IEEE Press},
  address   = {Hoboken, NJ, USA},
  year      = {2013},
  isbn      = {978-1-118-02429-4},
  series    = {IEEE Press Series on Power and Energy Systems}
}

@inproceedings{kosterev2008wecc,
  author    = {Kosterev, Dmitry and Meklin, Anatoliy and Undrill, John
               and Lesieutre, Bernard and Price, William and Chassin,
               David and Bravo, Richard and Yang, Steve},
  title     = {Load Modeling in Power System Studies: {WECC} Progress
               Update},
  booktitle = {Proc.\ IEEE Power and Energy Society General Meeting},
  year      = {2008},
  pages     = {1--8},
  address   = {Pittsburgh, PA, USA},
  month     = {Jul.},
  doi       = {10.1109/PES.2008.4596557}
}

@book{milano2010,
  author    = {Milano, Federico},
  title     = {Power System Modelling and Scripting},
  publisher = {Springer},
  address   = {Berlin, Heidelberg, Germany},
  year      = {2010},
  series    = {Power Systems},
  volume    = {54},
  isbn      = {978-3-642-13668-9},
  doi       = {10.1007/978-3-642-13669-6}
}

@misc{hu2026compositional,
  author = {Zongqi Hu and Bai Cui},
  title  = {Compositional Power System Dynamic Model Using Causality-Aware Physics-Informed {DeepONet}},
  year   = {2026},
  month  = dec,
  note   = {Poster, NeurIPS 2026 Workshop on AI Foundations for Power Grids, Sydney, Australia},
  url    = {https://openreview.net/forum?id=4WsNqMTkkb}
}

\end{document}